\documentclass[10pt,conference]{IEEEtran}
\IEEEoverridecommandlockouts
\usepackage{cite}
\usepackage{amsmath,amssymb,amsfonts}
\usepackage{algorithmic}
\usepackage{graphicx}
\usepackage{textcomp}
\usepackage[table,xcdraw]{xcolor} 
\def\BibTeX{{\rm B\kern-.05em{\sc i\kern-.025em b}\kern-.08em
    T\kern-.1667em\lower.7ex\hbox{E}\kern-.125emX}}

\usepackage{ftnright}
\usepackage{xspace}
\usepackage{amsmath,amsfonts}
\usepackage{graphicx}
\usepackage{textcomp}
\usepackage{soul}
\usepackage{xspace}
\usepackage{url}
\usepackage{enumitem}
\usepackage{colortbl} 
\usepackage{hyperref}
\usepackage{cleveref}
\usepackage{listings} 
\usepackage{graphicx}
\usepackage{tcolorbox}
\usepackage{tikz}
\usetikzlibrary{calc}
\newcommand{\circled}[1]{\tikz[baseline=(ipm.base)]\node[circle,draw,inner sep=0.5pt,font=\scriptsize\bfseries](ipm){#1};}
\hypersetup{
    colorlinks=true,
    linkcolor=blue,
    filecolor=magenta,      
    urlcolor=cyan,
    pdftitle={Overleaf Example},
    pdfpagemode=UseNone,
    }
\usepackage[T1]{fontenc}
\usepackage[utf8]{inputenc}
\usepackage[english]{babel}

\usepackage{amsmath,amssymb,amsfonts}

\usepackage[table,xcdraw]{xcolor}

\usepackage{graphicx}
\usepackage{booktabs}
\usepackage{multirow}
\usepackage{adjustbox}
\usepackage{float}
\usepackage{subcaption}
\usepackage{wrapfig}
\usepackage{epstopdf}
\usepackage{xspace}

\usepackage{verbatim}
\usepackage{listings}
\usepackage{algorithmic}
\usepackage{tcolorbox}
\usepackage{todonotes}

\usepackage{cite}
\usepackage{url}
\usepackage{doi}
\usepackage{hyperref}
\usepackage{orcidlink}
\usepackage{cleveref}

\hypersetup{
    colorlinks=true,
    linkcolor=blue,
    filecolor=magenta,
    urlcolor=cyan,
    pdftitle={Overleaf Example},
    pdfpagemode=UseNone
}

\crefformat{section}{\S#2#1#3}
\Crefformat{section}{\S#2#1#3}

\newcommand{\code}[1]{\texttt{#1}}

\newcommand{\scode}[1]{{\small\texttt{#1}}}

\newcommand{\mypara}[1]{%
  \noindent\textbf{#1. }\ignorespaces
}

\newcommand*{\eg}{e.g.\@\xspace}
\newcommand*{\ie}{i.e.\@\xspace}

\definecolor{ghostwhite}{rgb}{0.97,0.97,1.0}
\definecolor{dollarbill}{rgb}{0.52,0.73,0.4}
\definecolor{beaublue}{rgb}{0.74,0.83,0.9}
\definecolor{ao(english)}{rgb}{0.0,0.5,0.0}
\definecolor{amaranth}{rgb}{0.9,0.17,0.31}
\definecolor{cerublue}{rgb}{0.16,0.32,0.75}
\definecolor{frenchblue}{rgb}{0.0,0.45,0.73}
\definecolor{iceberg}{rgb}{0.44,0.65,0.82}
\definecolor{blue-violet}{rgb}{0.24,0.17,0.99}
\definecolor{darkorchid}{rgb}{0.6,0.2,0.8}
\definecolor{my-violet}{rgb}{0.80,0.79,1.00}
\definecolor{ao}{rgb}{0.0,0.0,1.0}
\definecolor{atomictangerine}{rgb}{1.0,0.6,0.4}
\definecolor{alizarin}{rgb}{0.82,0.1,0.26}
\definecolor{americanrose}{rgb}{1.0,0.01,0.24}
\definecolor{amber}{rgb}{1.0,0.75,0.0}
\definecolor{amber(sae/ece)}{rgb}{1.0,0.49,0.0}

\newtcolorbox{quotebox}{
    colback=dollarbill!50,
    colframe=black,
    boxrule=0.4pt,
    fonttitle=\bfseries,
    top=2pt,
    bottom=2pt,
    left=2pt,
    right=2pt,
    before skip=2pt,
    after skip=2pt
}

\definecolor{mGreen}{rgb}{0,0.6,0}
\definecolor{mGray}{rgb}{0.5,0.5,0.5}
\definecolor{mPurple}{rgb}{0.58,0,0.82}
\definecolor{backgroundColour}{rgb}{0.99,0.99,0.97}

\lstdefinestyle{CStyle}{
    backgroundcolor=\color{backgroundColour},
    commentstyle=\color{mGreen},
    keywordstyle=\color{magenta},
    numberstyle=\color{mGray},
    stringstyle=\color{mPurple},
    basicstyle=\ttfamily\fontsize{7}{7}\selectfont,
    breakatwhitespace=false,
    breaklines=true,
    captionpos=b,
    keepspaces=false,
    numbers=left,
    stepnumber=1,
    firstnumber=1,
    numbersep=3pt,
    showspaces=false,
    showstringspaces=false,
    showtabs=false,
    tabsize=2,
    language=ML,
    aboveskip=-2.7pt,
    belowskip=-2.7pt
}

\newcommand{\NumAnomalies}{26\xspace}
\newcommand{\NumReported}{22\xspace}
\newcommand{\NumConfirmed}{12\xspace}
\newcommand{\NumFixed}{11\xspace}
\newcommand{\NumPatches}{7\xspace}
\newcommand{\NumAcceptedPRs}{6\xspace}
\newcommand{\NumNoFixReports}{9\xspace}
\newcommand{\NumNotReported}{1\xspace}

\newcommand{\NumFixedBeforeReport}{3\xspace}
\newcommand{\noOfImpl}{11\xspace}
\newcommand{\noOfComp}{5\xspace}

\newcommand{\isabelleshort}{Isabelle/HOL\xspace}
\newcommand{\afl}{AFL}

\newcommand{\verilex}{\textsc{Verilex}}

\makeatletter
\newcommand{\linebreakand}{%
    \end{@IEEEauthorhalign}
    \hfill\mbox{}\par
    \mbox{}\hfill\begin{@IEEEauthorhalign}
}

\usepackage{tikz}
\renewcommand{\circled}[1]{%
  \tikz[baseline=(char.base)]{
    \node[draw, circle, inner sep=1.1pt, line width=0.5pt]
    (char) {\sffamily\bfseries\footnotesize#1};
  }%
}

\newcommand{\pipelineRange}{\circled{1}-\circled{5}\xspace}
\newcommand{\pipelinePoly}{\circled{5}\xspace}
\newcommand{\pipelinePolyARM}{\circled{4}\xspace}
\newcommand{\pipelineGUI}{\circled{3}\xspace}
\newcommand{\pipelineExsSolvers}{\circled{2}\xspace}
\newcommand{\pipelineUnifier}{\circled{1}\xspace}

\makeatother

\begin{document}

\title{Testing the Isabelle Ecosystem: An Empirical Study}

\author{
    \IEEEauthorblockN{Mohammad Abdulaziz}
    \IEEEauthorblockA{\textit{King's College London}, UK \\}
    \and
    \IEEEauthorblockN{Enzo Bestetti}
    \IEEEauthorblockA{\textit{King's College London}, UK \\}
    \and
    \IEEEauthorblockN{Karine Even-Mendoza}
    \IEEEauthorblockA{\textit{King's College London}, UK \\}
    
        \linebreakand
        
    \IEEEauthorblockN{Bartosz G{\l}owacki}
    \IEEEauthorblockA{\textit{King's College London}, UK \\}
    \and
    \IEEEauthorblockN{Aravinth Kaneshalingam}
    \IEEEauthorblockA{\textit{King's College London}, UK \\}
    \and
    \IEEEauthorblockN{Jiangjing Xu}
    \IEEEauthorblockA{\textit{King's College London}, UK \\}
}

\maketitle

\begin{abstract}

We present a study of testing approaches for the Isabelle theorem prover, a widely used proof assistant, and its components. Our methodology decomposes the Isabelle system into subsystems, each centred on the interaction between two components. We investigate \noOfComp{} interaction points: 1.~the kernel's higher-order unifier, which is in the trusted core, 2.~Sledgehammer's interface to external provers, 3.~Isabelle/jEdit and the PIDE layer, 4.~the Poly/ML compiler frontend and runtime on ARM64, and 5.~the lexer of Poly/ML, as a standalone component on x86-64.
We have investigated \noOfImpl{} testing pipelines for the \noOfComp{} interaction points. 
We report statistics per pipeline: findings, testing metrics such as coverage, and software engineering metrics such as the time from report to patch acceptance. 

We uncovered \NumAnomalies{} distinct anomalies. We reported \NumReported{} findings to developers: \NumConfirmed{} were confirmed and \NumFixed{} were fixed in response to our reports. Further, we developed \NumPatches{} patches, \NumAcceptedPRs{} of which were accepted. 
Notably, we uncovered a soundness defect that allows proofs of \texttt{False}.

\end{abstract}

\begin{IEEEkeywords}
Isabelle, Fuzzing, Unification, Solvers, Sledgehammer, Isabelle/jEdit, Poly/ML, AFL
\end{IEEEkeywords}

\section{Introduction}
\label{sec:into}

Proof assistants, such as Isabelle~\cite{wenzel2025isabelle}, are used to formally verify software, hardware, and mathematics; notable examples include the verification of the seL4 operating system kernel~\cite{klein2009sel4}, of the Nitro Isolation Engine of the hypervisor of Amazon's EC2~\cite{awsNitroBlog}, and of Apple's implementations of the post-quantum algorithms ML-KEM and ML-DSA~\cite{appleCorecryptoBlog}, all in Isabelle, and parts of the formal proof of the Kepler conjecture~\cite{KeplerConjecture}.
In November 2026, the Lean FRO and the Mathlib Initiative certified a proof of the Riemann Hypothesis in the Lean proof assistant~\cite{leanRH}.

Much of the appeal of a proof assistant rests on the correctness guarantees it gives for the systems verified with it.
These guarantees are only valid if the proof assistant is sound, \ie{} if it can only prove true statements.
To make soundness easier to establish, Isabelle, like many other proof assistants, follows the LCF architecture~\cite{milner1972logic,paulson1994isabelle}: theorems are values of an abstract type that can only be constructed by a small trusted kernel, which implements the inference rules of the logic, so that the soundness of the whole system is reduced to the correctness of the kernel.
Indeed, because soundness is critical, much work has been dedicated to ensuring and analysing the soundness of proof assistants.

Implementation mistakes, rather than errors in the logic, can break soundness: for Isabelle, see Kun\v{c}ar's work on the correctness of its checker for cyclic definitions and overloading~\cite{kuncarTypeClass}; the Rocq developers maintain a list of critical bugs, which includes soundness bugs~\cite{Rocq}; and Paulson~\cite{Larry} and de~Moura~\cite{DeMoura} have recently discussed the topic in blog posts.
Recent examples in Isabelle are the defects in its kernel that were fixed for Isabelle2026,\footnote{Changesets \texttt{e55fc9c406fb}, \texttt{9f8ac267f0cb}, \texttt{2e4f3b1f72a6}, \texttt{f2ab3b281409}, and \texttt{62c598aa45f5} of the Isabelle repository. More such defects circulated by email among Isabelle users and developers in October 2026.} which are reached not by an ordinary proof, but by a program in ML, Isabelle's implementation language, which calls the functions of the kernel directly.
Another, less studied, property is the reliability of the proof assistant itself and of its components: does the proof assistant crash or hang, and do the tools that it depends on, \eg{} the compiler used to build it, work reliably?
Although a crash or hang does not invalidate the guarantees given for a verified system, reliability is still relevant, since an unreliable proof assistant is substantially harder to use.

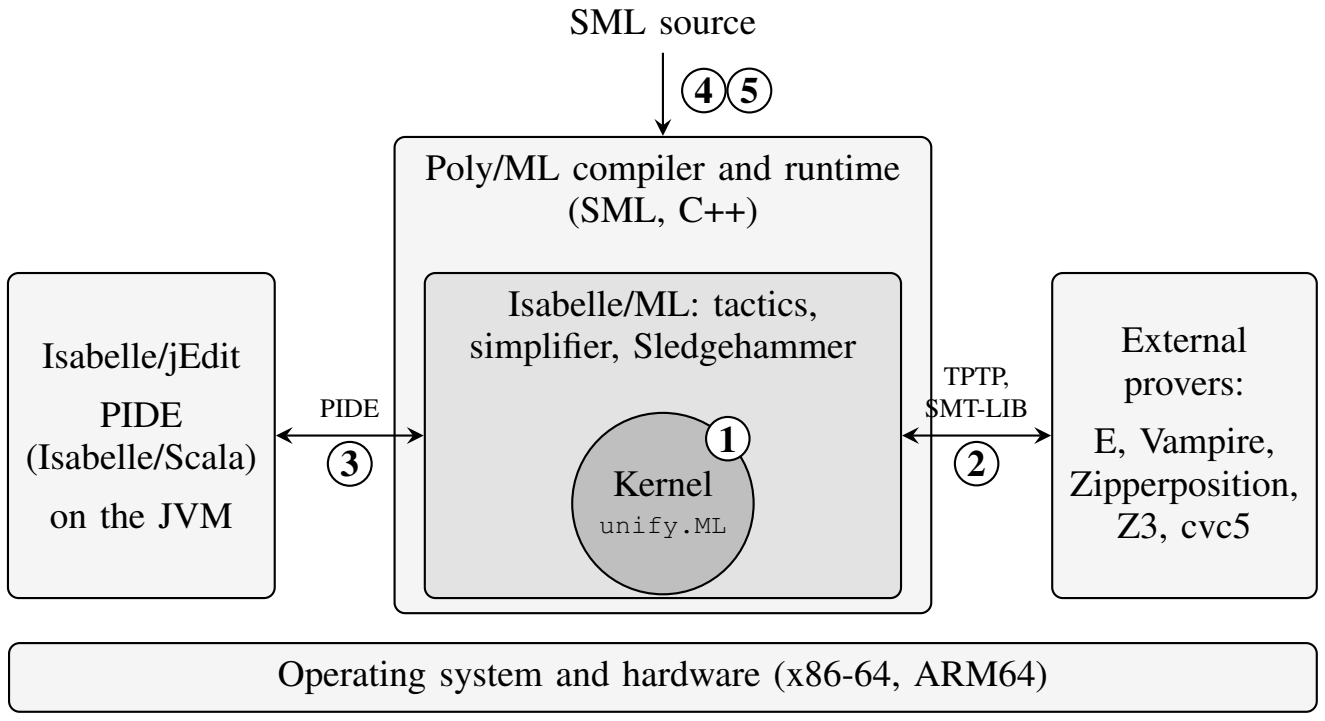
\begin{figure}[t]
\centering
\begin{tikzpicture}[
    font=\scriptsize, >=stealth,
    box/.style={draw, rounded corners=2pt, align=center},
    ip/.style={circle, draw, fill=white, inner sep=0.8pt, font=\scriptsize\bfseries
}]
  \node[box, fill=gray!8, minimum width=3.55cm, minimum height=3.15cm] (poly) at (0,0) {};
  \node[anchor=north, align=center] at (poly.north) {Poly/ML compiler and runtime\\(SML, C++)};
  \node[box, fill=gray!22, minimum width=3.15cm, minimum height=2.15cm] (isaml) at (0,-0.4) {};
  \node[anchor=north, align=center] at (isaml.north) {Isabelle/ML: tactics,\\simplifier, Sledgehammer};
  \node[circle, draw, fill=gray!50, align=center, minimum size=1.2cm, inner sep=0pt] (kernel) at (0,-0.85) {Kernel\\[-1pt]{\tiny\texttt{unify.ML}}};
  \node[box, fill=gray!8, minimum width=1.75cm, minimum height=2.15cm] (jvm) at (-3.45,-0.4) {Isabelle/jEdit\\[3pt]PIDE\\(Isabelle/Scala)\\[3pt]on the JVM};
  \node[box, fill=gray!8, minimum width=1.75cm, minimum height=2.15cm] (atp) at (3.45,-0.4) {External\\provers:\\[3pt]E, Vampire,\\Zipperposition,\\Z3, cvc5};
  \node[box, fill=gray!8, minimum width=8.65cm, minimum height=0.45cm] (os) at (0,-2.0) {Operating system and hardware (x86-64, ARM64)};
  \draw[<->] (jvm.east |- isaml.west) -- node[above, font=\tiny]{PIDE} node[ip, below=1pt]{3} (isaml.west);
  \draw[<->] (isaml.east) -- node[above, font=\tiny, align=center]{TPTP,\\SMT-LIB} node[ip, below=1pt]{2} (atp.west |- isaml.east);
  \draw[->] ($(poly.north)+(0,0.55)$) node[above, font=\scriptsize]{SML source} -- (poly.north);
  \node[ip, anchor=west] at ($(poly.north)+(0.12,0.3)$) {4};
  \node[ip, anchor=west] at ($(poly.north)+(0.42,0.3)$) {5};
  \node[ip] at (kernel.north east) {1};
\end{tikzpicture}
    \caption{The Isabelle system and its components, arranged around the kernel. The numbered markers are the interaction points we test: 
    (1)~the kernel's higher-order unifier, which is inside the trusted core; 
    (2)~Sledgehammer's interface to external provers; 
    (3)~the PIDE layer and Isabelle/jEdit; 
    (4)~the Poly/ML compiler frontend and runtime on ARM64; and 
    (5)~the Poly/ML lexer, as a standalone component on x86-64, which Isabelle uses only on ML code that its own lexer has accepted.
    }
\label{fig:isabelle-components}
\end{figure}

Applying modern testing methods to a proof assistant such as Isabelle can thus serve three purposes: 1.~identifying previously unknown soundness issues, 2.~finding crashes and hangs that compromise system usability, and 3.~identifying unexpected behaviours that, while not affecting soundness, reveal scenarios insufficiently considered in the design.

However, testing proof assistants can be challenging.
This is due to the diversity of their software components, architectures, and execution environments. 
A proof assistant like Isabelle consists of a large and heterogeneous software stack (\Cref{fig:isabelle-components}): its kernel; tools and proof procedures implemented in Isabelle/ML; the Poly/ML compiler and runtime, written in \textit{Standard ML} (SML) and C++; the \textit{Prover IDE} (PIDE) and its frontend Isabelle/jEdit, which run on the \textit{Java Virtual Machine} (JVM); and external \textit{Automated Theorem Provers} (ATPs) and SMT solvers, which are developed independently of Isabelle.
The external provers alone include Zipperposition (approximately 76{,}000 lines of OCaml), E (approximately 177{,}000 lines of C), and Vampire (approximately 170{,}000 lines of C++), so the input space of the whole system is too large for testing to cover.
Furthermore, like many other complex software systems, Isabelle lacks a formal (or otherwise complete) specification of its expected behaviour, since it operates in an extensive context, \eg{} with a user, an operating system, and a network connection; accordingly, there is no oracle for the system as a whole.


To overcome the aforementioned two challenges, we test Isabelle at its interaction points, \ie the places where one component passes data to another, either in a defined format, \eg SML source or a TPTP problem, or through a call, \eg from rule resolution to the unifier (\Cref{fig:isabelle-components}).
Although Isabelle as a whole has no specification, each interaction point either has a precise specification, \eg{} the definition of a unifier or the SMT-LIB standard, or is of a kind for which testing methods are established, \eg{} a graphical frontend, so each has an oracle.
For each interaction point we build 1.~a harness that isolates the component, 2.~a strategy to generate or mutate inputs, and 3.~an oracle, which is derived from the specification where there is one, and is otherwise a crash, a hang, or a difference between two implementations or execution modes.

We applied this approach at five interaction points (\Cref{fig:isabelle-components}): \pipelineUnifier{}~the higher-order unifier, which is a trusted part of Isabelle's kernel; \pipelineExsSolvers{}~Sledgehammer's interface to external provers; \pipelineGUI{}~the PIDE layer and Isabelle/jEdit; \pipelinePolyARM{}~the Poly/ML compiler frontend and runtime on ARM64; and \pipelinePoly{}~the lexer of Poly/ML, as a standalone component, which Isabelle uses only on ML code that its own lexer has already accepted.
Our \noOfImpl{} testing pipelines found \NumAnomalies{} distinct anomalies; we reported \NumReported{} of them, the developers confirmed \NumConfirmed{} and fixed \NumFixed{}, and \NumAcceptedPRs{} of our \NumPatches{} patches were accepted.
Most importantly, at \pipelineUnifier{} we found a defect in the unifier that admits a proof of \texttt{False}.
Note that the reports that the developers did not consider as requiring a fix also show what the Isabelle community considers to be a defect, which, for the interaction points without a specification, is a first step towards one.

\mypara{Contributions}
Our contributions are 1.~the decomposition of Isabelle into interaction points, which applies beyond Isabelle, 2.~\noOfImpl{} testing pipelines for \noOfComp{} interaction points, with an evaluation of which approaches worked where, 3.~the findings, including a soundness defect in the kernel, and 4.~an artefact (\cref{sec:artifact}).

\section{Background}
\label{sec:back}


\textit{Isabelle}~\cite{paulson1994isabelle} is a proof assistant for the development and checking of formal mathematical proofs, most popularly in Higher-Order Logic (HOL)~\cite{IsabelleHOLRef}.
Isabelle combines automated proof checking with an interactive proof development environment.
Definitions and statements about those definitions which are to be proven can be declared by the user in a formal language, \eg{} based on Church's simple type theory~\cite{DBLP:journals/jsyml/Church40,DBLP:conf/colog/Paulson88} for \isabelleshort{}.
\isabelleshort{}'s language, however, has a number of features that are either added to or built upon simple type theory, like locales~\cite{LocalesKammueler}, type classes, and facilities to define and reason about algebraic datatypes~\cite{datatypesIsabelle} and recursive functions~\cite{functionPackageIsabelle}.
Proofs for claims in \isabelleshort{} are either fully automatically constructed by Isabelle or, if that fails, the user provides higher-level arguments for the proofs and Isabelle tries to bridge the gaps in those arguments.
This continues until a full formal proof, down to the axioms, is constructed.

\textit{Fuzzing}, a widely used automated random testing technique where the \textit{System Under Test} (SUT) is executed with large numbers of generated inputs (test inputs or seeds), has found correctness, robustness, and security defects in many SUTs \cite{11121722,grayc2023,285385,FuzzQ,10.1145/3428264,meng2024large,AFLNET,c5:Xia2024,c4:Yang2023,LLM:Fuzzer:2024,afl-fuzz}.

Fuzzing can be categorised by the level of knowledge of the system exposed to the fuzzer. 
In \textit{blackbox fuzzing}, inputs are generated without any knowledge of the internal structure or execution of the SUT \cite{even2022csmithedge,10.1145/96267.96279,c3:Yang2011}. \textit{Greybox fuzzing} uses lightweight runtime feedback, such as code coverage or crash information \cite{11121722,grayc2023,257204,AFLNET} or entropy \cite{10.1145/3368089.3409748,Even-Mendoza:2026:SSBSE}, to guide input mutation, seed prioritisation and exploration. \textit{Whitebox fuzzing} assumes full knowledge of the SUT, applying techniques such as program analysis or symbolic reasoning to guide input generation \cite{10.5555/1855741.1855756,5070546,c4:Yang2023}. 
In recent years, AI-powered and LLM-based testing frameworks, including agentic systems such as WhiteFox \cite{c4:Yang2023}, Fuzz4All \cite{c5:Xia2024}, ChatAFL \cite{meng2024large} and SearchSYS \cite{11121722}, have incorporated generative AI into the fuzzing and testing process to improve \textit{test input diversification} (methods of creating and selecting diverse test inputs), semantic validity and code coverage, by request to generate seeds directly \cite{c5:Xia2024,11121722} or by enhancing the analysis \cite{c4:Yang2023,meng2024large}. Some of our pipelines use LLMs and agentic systems, and we evaluate their effectiveness on theorem prover tooling.

\textit{American Fuzzy Lop} (AFL)~\cite{afl-fuzz} and its maintained fork AFL++~\cite{257204} are coverage-guided greybox fuzzers: they mutate an \textit{input corpus} (seeds), typically at the byte level, and use instrumentation that records code coverage to keep the inputs that reach previously unseen behaviour, which has been effective in many domains~\cite{SnapFuzz,ApkFuzz,11121722,AFLNET}.
We use \afl++ for greybox fuzzing at interaction points \pipelineExsSolvers{}, \pipelinePolyARM{}, and \pipelinePoly{}.

In practice, fuzzing relies on \emph{test oracles} to determine whether a given execution reveals a potential defect. Most common oracles include crashes, hangs, and other forms of abnormal termination, such as memory safety violations and undefined behaviours, typically already embedded in the fuzzing framework \cite{LibAFL,afl-fuzz}. Such behaviours may indicate incorrect or unstable execution, since well-behaved SUTs are not expected to exhibit them under valid operation. 
Another important form of test oracle is \emph{differential testing}, which can detect behavioural discrepancies beyond crashes and hangs. Differential testing compares the behaviour of a SUT under semantically equivalent conditions, such as across independent implementations, compiler optimisation levels, architectures, or software versions. Differences in observed behaviour may indicate underlying inconsistencies that warrant further investigation. 

\section{Methodology}
\label{sec:method}

\Cref{fig:isabelle-components} shows the Isabelle system and the components which we consider, arranged around the kernel.
Isabelle defines theorem validity at the level of a formal logic implemented by this small trusted kernel~\cite{wenzel2025isabelle}.
Nonetheless, Isabelle is executed as a compiled program and therefore depends on a larger software and hardware stack for its correct execution~\cite{ken:thompson:hack,10.1145/358198.358210}.
Hence, we distinguish between logical validity, which is defined within the object logic and is independent of these implementation layers, and implementation correctness, which concerns the faithful realisation of the system by the underlying compiler, runtime environment, operating system and its utilities, and hardware.
Failures in these lower layers may affect the reliability of proof checking in practice, but they do not change the definition of validity in the logic.
We mostly test implementation correctness and reliability, rather than the soundness of the logic.
One interaction point is an exception: at the higher-order unifier that the kernel relies on (\pipelineUnifier{}), an implementation defect can violate the soundness of the logic itself, as we found (\cref{sec:res}).

Each testing pipeline combines, for one of the interaction points shown by the markers \pipelineUnifier{} to \pipelinePoly{} in \Cref{fig:isabelle-components}, the harness, the input-generation strategy, and the oracle of \cref{sec:into}, which are usually combined in a framework, \eg{} AFL++ or a blackbox grammar-based generator.
The anomalies that the oracle flags are then analysed mostly by hand.

\subsection{Why Test at Interaction Points?}
\label{sec:why}

\textit{Why should one test Isabelle at its interaction points, rather than testing the whole system end to end, or testing each component in isolation?}
Testing the components separately reduces the input space, and the data format at an interaction point defines the input space of its harness.
More importantly, although Isabelle as a software system has no specification, each of its interaction points is one of two kinds of system that we know how to test.
The first kind has a precise specification, which gives the oracle directly: every result of the higher-order unifier (\pipelineUnifier{}) must be a unifier~\cite{huet1975unification}, the input and output languages of the external provers (\pipelineExsSolvers{}) and their logics are fixed by the TPTP~\cite{sutcliffe_tptp} and SMT-LIB~\cite{smtlib} standards, and the input language of the SML compiler (\pipelinePolyARM{}, \pipelinePoly{}) has a formal definition~\cite{milnerDefinitionStandardML1997}.
The second kind has no precise specification, but is of a kind for which testing methods are established: the prover IDE (\pipelineGUI{}) is an interactive frontend, which we test with methods for such systems, \eg{} automated GUI testing~\cite{Sapienz,10.1109/ICSE-C.2017.8}, with their implicit oracles, \eg{} crashes, hangs, and uncaught exceptions, and with a comparison with batch processing that is restricted to whether each theory is accepted.

Also, the two sides of an interaction point are often developed by different people, who make different assumptions about the shared format.
For instance, Sledgehammer emits Isabelle constants whose names are TPTP keywords, such as \texttt{cnf}, without renaming them, which Zipperposition rejects but E and Vampire accept (Example~\#2 in \cref{sec:res}).
Similarly, E crashed on 15 of 30 problems exported by Sledgehammer, because Sledgehammer attaches annotations to formulas in a form of the TPTP syntax that E's parser did not accept; this crash was present in several releases of E, including the one bundled with Isabelle (Pipeline~\circled{C} in \cref{sec:impl}).
However, testing at interaction points has a limitation: even when constrained by the other component's possible input formats, a harness can produce inputs that the component on the other side would never produce, so an anomaly that it finds does not necessarily affect Isabelle users.
To account for this, we report which findings at interaction point \pipelineExsSolvers{} are reachable through inputs that Sledgehammer produces in normal use: of its six findings, two, the keyword collision (Example~\#2) and the crash of E, are reachable, and the other four, two defects in Zipperposition and two crashes of Z3, were found with inputs that Sledgehammer did not produce.

\subsection{The Interaction Points}
\label{sec:ips}

\mypara{\pipelineUnifier{} The kernel's higher-order unifier}
Unlike the other four interaction points, this one lies inside the trusted core, so a defect here can make the kernel accept a false theorem, rather than only crash the system or mislead the user.
The kernel discharges rule resolution by higher-order unification, implemented in \texttt{unify.ML} and called from \texttt{thm.ML}; the kernel applies the substitutions that the unifier returns without checking them further.
The specification of this interaction point is the definition of a unifier: every substitution that the unifier returns must be well-typed and must make the two sides of each disagreement pair equal up to $\beta\eta$-conversion~\cite{huet1975unification}.
(Note that higher-order unification is undecidable, so we cannot check that the unifier finds every unifier, but we can check that every substitution that it returns is one, which is what matters for Isabelle's soundness.)
The oracle is a set of executable invariants derived from this definition: well-typedness of the substituted terms under the normalised type environment, preservation of typing across instantiation, and $\beta\eta$-normal-form equivalence of the fully resolved disagreement pairs.
The input is a unification problem, either in a candidate theory written by a language model or generated by an in-memory harness in Poly/ML (\S\ref{sec:impl}).
This interaction point gave the most consequential result of the study, a defect in \texttt{unify.ML} that admits proofs of \texttt{False} in Isabelle2025-2, in Isabelle2026, and in the development version at the time of our campaigns; after our report, it was fixed in Isabelle2026-AFP, a patched release of Isabelle2026 with which the AFP checks submissions, and in the development version of Isabelle.

\mypara{\pipelineExsSolvers{} Sledgehammer and external provers}
Sledgehammer~\cite{paulson_blanchette_sledgehammer} translates a higher-order goal into the TPTP language~\cite{sutcliffe_tptp} or into SMT-LIB, sends it to external ATPs and SMT solvers, and reads back the proofs that they find.
This interaction point therefore has three serialisation layers: the TPTP problems written by \texttt{atp\_problem.ML}, the proofs in the TSTP format read by \texttt{atp\_proof.ML}, and the SMT-LIB exchange handled by \texttt{smt\_solver.ML}.
The external provers are not trusted: Sledgehammer reconstructs every proof that they find through the kernel, so a defect in a prover or in the encoding cannot compromise soundness, but it reduces the number of goals that Sledgehammer proves.
We mainly test E~\cite{schulz_e_prover}, written in C, and Zipperposition~\cite{bentkamp_blanchette_cruanes_zipperposition}, written in OCaml, both of which are bundled with Isabelle2025-2, with Vampire~\cite{kovacs_voronkov_vampire} as a reference TPTP parser, and Z3 and cvc5 for SMT-LIB.
Both sides of this interaction point are specified.
Sledgehammer encodes a higher-order goal as a problem in a logic whose syntax and semantics are fixed by the TPTP~\cite{sutcliffe_tptp} and SMT-LIB~\cite{smtlib} standards, and it decodes the prover's answer, an SZS status or a TSTP derivation from an ATP and an SMT-LIB response from an SMT solver, whose meaning is fixed by the same standards.
Accordingly, a prover that rejects a well-formed problem, two provers that give contradictory answers to the same problem, and two versions of an SMT solver that disagree on satisfiability all contradict the specification, and so does a problem that Sledgehammer emits outside the standard.
The oracles are crashes and hangs, differences between provers on the same exported problem, and differences between SMT solvers and between versions of the same SMT solver.

\mypara{\pipelineGUI{} PIDE and Isabelle/jEdit}
The Prover IDE (PIDE) connects the Isabelle/ML process, which runs the kernel, to the Isabelle/jEdit editor: Isabelle/Scala, which runs on the JVM, coordinates updates to the document model, manages asynchronous proof processing, and renders the results in the editor.
A defect at this interaction point cannot make the kernel accept a false theorem, but it can make the editor display a state that contradicts what the kernel computed, \ie a Pollack-inconsistency~\cite{wiedijk_pollack-inconsistency_2012}.
Unlike the other interaction points, this one has no precise specification: beyond the requirement that the editor agrees with the kernel, nothing fixes what it should display, or when.
It is, however, an interactive frontend, a kind of system for which testing methods are established, such as automated GUI testing~\cite{Sapienz,10.1109/ICSE-C.2017.8}, with implicit oracles such as crashes, hangs, and uncaught exceptions.
We test this interaction point in three ways.
In differential testing, theories from the AFP, mutated by operators such as replacing conjunctions by disjunctions or replacing a proof method by \texttt{sorry}, are processed both through the Isabelle server, which uses PIDE, and in batch mode by \texttt{isabelle build}.
Since the developers consider differences in how the two report errors to be expected, the oracle compares only their verdicts, \ie whether each theory is accepted, and a disagreement would be a Pollack-inconsistency.
In whitebox testing of Isabelle/Scala, a language model (mistral-large-latest, April 2026) suggests candidate defects in the source code, which we then check manually and turn into standalone tests.
In agentic testing, language-model agents write adversarial theories and observe the state of the jEdit window.

\mypara{\pipelinePolyARM{} Poly/ML frontend and runtime (ARM64)}
Poly/ML~\cite{PolyMLFAQ} is the SML implementation on which Isabelle runs: it compiles Isabelle's ML code, including the kernel, and its runtime executes the result.
Accordingly, Poly/ML is below the kernel in \Cref{fig:isabelle-components}, and the correctness of the kernel, as a program, assumes that Poly/ML compiles and runs it correctly.
At this interaction point we test the Poly/ML frontend as a whole on ARM64, which is increasingly used in developer machines (\eg{} Apple Silicon) and in cloud infrastructure (\eg{} AWS Graviton): the lexer, the recursive-descent parser (\texttt{ParseDec.ML} and related modules), and the C++ runtime library (\texttt{libpolyml}), which includes ARM64-specific code for calling conventions, stack frame management, and native code generation (\texttt{arm64.cpp}).
This interaction point has a precise specification, the Definition of Standard ML~\cite{milnerDefinitionStandardML1997}, under which SML is type-safe, \ie a well-typed program cannot go wrong; accordingly, a crash or a memory error while compiling or running an SML program, or the acceptance of an ill-typed one, contradicts the specification.
The input is an SML program given to the \texttt{poly} binary, and the oracles are crashes, hangs, and reports from AddressSanitizer (ASAN) and UndefinedBehaviorSanitizer (UBSAN), which detect such violations in the compiler and its runtime.
ARM64 enforces stricter alignment requirements and calling conventions than x86-64, so undefined behaviour that has no visible effect on x86-64 can cause a fatal error on ARM64, which is why we test this platform separately.

\mypara{\pipelinePoly{} Poly/ML lexer (x86-64)}
Like \pipelinePolyARM{}, this interaction point is the input of Poly/ML, but here we test only its lexer (the \texttt{LEX\_} functor), a hand-written scanner for identifiers, numeric literals, string and character constants, comments, and reserved words, as a standalone component on x86-64.
Note that Isabelle tokenises ML code with its own lexer and then passes the text of the accepted tokens, separated by spaces, to Poly/ML, whose lexer reads it again; accordingly, a defect in Poly/ML's lexer can in principle affect Isabelle, namely when Isabelle's lexer accepts an input that triggers it (\cref{sec:res}).
The oracle is derived from the specification: we compare Poly/ML's tokens with those of a reference lexer whose regular expressions are derived from the Definition of Standard ML \cite{milnerDefinitionStandardML1997}.


\section{Evaluation}
\label{sec:eval}

Our study has two dimensions: the \textit{component tested} (\cref{sec:sut}), which we call the \textbf{\textit{SUT}}, and the \textit{testing approach applied} (\cref{sec:impl}), which we call \textbf{\textit{testing pipelines}}. 
We evaluate our approach in terms of \emph{findings}: distinct anomalous behaviours or inconsistencies observed via \noOfImpl{} pipelines, at the \pipelineRange interaction points (\Cref{fig:isabelle-components}).
%
We define a \emph{subsystem} as an interaction point shown in~\Cref{fig:isabelle-components} together with the two components
it connects in \cref{sec:sut}. We therefore ask:

\begin{enumerate}[label=\textbf{RQ\arabic*.}, ref=RQ\arabic*, leftmargin=*]
    \item \label{RQ1 (Findings by Component):}
\textit{Can testing methodologies lead to findings in the subsystems of
the Isabelle system without a formal
specification of the whole system}?
\end{enumerate}

We assess the practical value of each testing approach's findings through developer confirmations and resulting fixes. Following a recent study of GitHub issues and hot fixing in the wild \cite{BugsWildEASE2026}, we examine two time intervals: from our report to the submission of a fix, and from that submission to the merge of the fix. Note that only some of the systems that we test take pull requests on GitHub; for the others, \eg{} Isabelle, a fix is submitted as a patch by email, or committed by the developers. Specifically, we ask: 

\begin{enumerate}[label=\textbf{RQ\arabic*.}, ref=RQ\arabic*, leftmargin=*,start=2]
    \item \label{RQ2 (Comparison of Testing Approaches):} \textit{How do the testing approaches compare across the studied components in terms of distinct findings, developer confirmations, resulting fixes, and the time intervals from report to fix submission and from fix submission to merge?}
\end{enumerate}

\subsection{(Sub-)System Under Test}
\label{sec:sut}
Each of the five interaction points in \Cref{fig:isabelle-components} (\cref{sec:method}) is a \textit{(Sub-)System Under Test} (SUT) in this study.
We report the versions used for each campaign. 

\mypara{\pipelineUnifier{} Kernel and higher-order unifier}
Interaction point \pipelineUnifier{} connects kernel rule resolution
(\texttt{thm.ML}) and the higher-order unifier (\texttt{unify.ML}).
We ran the campaigns on the development version at changeset \code{09a9a2a03c07} (25 October 2026), which is later than \code{Isabelle2026}; all kernel findings were also tested against \code{Isabelle2026}.

\mypara{\pipelineExsSolvers{} Sledgehammer and external provers}
Interaction point \pipelineExsSolvers{} connects Sledgehammer, within Isabelle/ML, and the external ATPs and SMT solvers.
We test \code{Isabelle2025-2} with its bundled provers
Zipperposition~2.1 and E~3.2.5-ho, and we compare the bundled Z3~4.4.0 and cvc5~1.2.0 with Z3~4.16.0 and cvc5~1.3.4-dev; the \afl++ campaign runs in a Dockerised ARM64 Ubuntu~22.04 environment.

\mypara{\pipelineGUI{} PIDE and Isabelle/jEdit}
Interaction point \pipelineGUI{} connects Isabelle/jEdit and Isabelle/ML through PIDE.
We target \code{Isabelle2025} (Ubuntu 22.04, bundled JDK 21, \code{x86\_64}).

\mypara{\pipelinePolyARM{} Poly/ML frontend and runtime (ARM64)}
At point \pipelinePolyARM{}, we test the Poly/ML frontend through direct
invocation on ARM64, which underlies Isabelle/ML.
We test commit
\href{https://github.com/polyml/polyml/tree/dfb7e03b6378a61b701388241af7d8d37e57d319}{\texttt{dfb7e03} of Poly/ML's main branch}, which is a development version later than the most recent stable release, 5.9.2.

\mypara{\pipelinePoly{} Poly/ML lexer (x86-64)}
The SUT at point \pipelinePoly{} is Poly/ML's lexical analyser, tested standalone, which Isabelle uses only on ML code that its own lexer has accepted.
The Definition of Standard ML, Revised (ML97)
\cite{milnerDefinitionStandardML1997} serves as the primary
reference for the lexical behaviour.


\Cref{tab:res:rq1} gives the experimental setup at each interaction point and the kind of each pipeline, which we describe next.
\setlength{\tabcolsep}{3pt}   
\begin{table}[t]
  \centering
  \footnotesize
\caption{Setup per SUT. \textit{\textbf{\#Im.}}: number of pipelines; \textbf{\textit{Pipelines}}: pipelines by kind (whitebox, greybox, or blackbox); \textbf{\textit{R?}}: reproducible (P: only the campaigns, not the LLM agent's runs that wrote them); \textbf{\textit{TO}}: timeout per test input.}
\label{tab:res:rq1}
\begin{tabular}{@{}cr>{\raggedright\arraybackslash}p{0.19\linewidth}l>{\raggedright\arraybackslash}p{0.1\linewidth}>{\raggedright\arraybackslash}p{0.4\linewidth}@{}}
\toprule
SUT & \#Im. & Pipelines & R? & TO & Experimental Setup \\
\midrule
\pipelineUnifier{} & 1 & white: A & P & 1 s & 2$\times$ AMD EPYC 7343 (32 cores), 384\,GB RAM, Ubuntu 22.04. \\
\pipelineExsSolvers{} & 5 & white: B; grey: E; black: C, D, F & Y & 3--30 s & Apple M1 Pro, 16\,GiB RAM (arm64). \\
\pipelineGUI{} & 3 & white: H; black: G, I & N & NA & Intel Core i5-9300H, 32\,GB RAM, x86\_64 Linux; agentic testing: Windows, 16\,GB RAM. \\
\pipelinePolyARM{} & 1 & grey: J & Y & 10\,s, 5\,s & AWS Graviton3, 4 vCPUs, 8\,GiB RAM. \\
\pipelinePoly{} & 1 & grey: K & Y & 300 s & AMD Ryzen 7, 32\,GB RAM, Arch Linux. \\
\midrule
\rowcolor[HTML]{EFEFEF}
Total & 11    \\
\bottomrule
\end{tabular}
\end{table}

\subsection{Testing Pipelines and Campaigns}
\label{sec:impl}
We apply the framework in \cref{sec:method} to a range of testing approaches to test the interaction points of the Isabelle system (\Cref{fig:isabelle-components}), including white-, grey-, blackbox testing, coverage-guided and grammar-based fuzzing, LLM-assisted and agentic testing, and differential testing.

We implement \noOfImpl{} testing pipelines across the five interaction points described in \cref{sec:ips}.
Each pipeline combines a test harness, which isolates and executes the component, a strategy for generating or mutating test inputs, an oracle, and a method for analysing the results.
We describe the resulting \noOfImpl{} testing pipelines below and use them to answer our RQs in \cref{sec:res}; pipelines \circled{D}, \circled{E}, and \circled{I} found nothing.

\mypara{Pipeline \circled{A}, SUT \pipelineUnifier{}: \textit{LLM-Guided Mathematical Oracle Fuzzing of Kernel and Definitional Subsystems}}
The campaign has two stages.
First, we gave an LLM agent (GLM5.3) prior known defects (from Isabelle's commit history).
We asked it to derive further ones by investigating the sources and to use Isabelle as the oracle at this stage, since a theory that proves \texttt{False} without axioms, \texttt{sorry}, or oracles is a soundness failure.
Second, we asked an agent with the same model to fuzz the unifier, then each subsystem that it considered likely to have similar defects, and then the interactions between two, three, and four subsystems, \eg between variable unification and type unification; for each, it wrote the harness and the seeds under our supervision.
The subsystems are six parts of the Pure kernel (in \texttt{thm.ML}, \texttt{unify.ML}, \texttt{sorts.ML}, \texttt{defs.ML}, and \texttt{logic.ML}) and seven definitional packages and proof reconstructors (\texttt{pattern.ML}, the simplifier, \texttt{typedef}, the function and quotient packages, \texttt{inductive}, and Metis and Meson).
Note that these packages and reconstructors are outside the kernel and build their theorems through it, so an anomaly in them would be, \eg{} a crash, rather than a soundness defect.
The inputs of the second stage are of three kinds: 1.~151 test configurations written by the agent for these subsystems and for five interactions between them, 2.~well-typed unification problems from a type-directed random generator over a fixed signature of schematic variables and constants, and 3.~mutants of 21 theorems of \texttt{Main}, such as \texttt{refl} and \texttt{conjI}, obtained by replacing applied constants with fresh schematic variables or with subterms of the other theorems.
All random choices are drawn from a linear congruential generator with a fixed seed per campaign, so the campaigns can be rerun from the harnesses and seeds in our artefact, whereas the runs of the agent that wrote them cannot be reproduced.
The harness is ML code inside an Isabelle theory, so it calls the same compiled \texttt{unify.ML} as the kernel: it passes each problem to \texttt{Unify.unifiers} or \texttt{Unify.smash\_unifiers}, as \texttt{Thm.bicompose} does.
It checks every returned environment against the three invariants of \pipelineUnifier{} (\cref{sec:ips}) before any theorem is built from it: it re-checks the type of every binding with \texttt{Term.type\_of}, and checks that the normalised and $\beta\eta$-contracted sides of each pair are well-typed and $\alpha$-equivalent.
An exception that escapes the unifier is also an anomaly, since the unifier signals failure by returning no unifier.
Each unifier call is bounded by 1\,s of wall-clock time.
We minimised each anomaly by hand, located the responsible code, and grouped the anomalies by root cause; an anomaly counts as a confirmed finding only after we replayed it as a standalone theory that imports \texttt{Main}, contains no ML code, axioms, or \texttt{sorry}, and whose final theorem depends on no oracle.

\mypara{Pipeline \circled{B}, SUT \pipelineExsSolvers{}: \textit{Source-Informed Test Generation of Sledgehammer’s ATP Interface}}
Manual audit of \verb|atp_problem.ML| and the Zipperposition~\cite{bentkamp_blanchette_cruanes_zipperposition}
TPTP lexer (\verb|Lex_tptp.mll|) identified locations where parser or serialiser assumptions appeared inconsistent. We target five attack surfaces: 1.~symbol escaping, 2.~type encoding, 3.~formula structure, 4.~advanced Isabelle constructs, and 5.~prover-specific behaviour. Targeted Isabelle theories were then constructed to drive Sledgehammer through the suspect code paths. 
Zipperposition was invoked with a 3-second internal timeout (\verb|--timeout 3|). 
This approach produced a corpus of Sledgehammer-exported TPTP problems. Following corpus minimisation, we retained 30 representative problems, reused as the initial corpus for Pipeline \circled{C}. 

\mypara{Pipeline \circled{C}, SUT \pipelineExsSolvers{}: \textit{Cross-Prover Differential Testing of Sledgehammer-Exported Problems}}
The same Sledgehammer-exported TPTP problems (initial corpus of 30 seeds) are dispatched to E prover~\cite{schulz_e_prover},
Vampire, and Zipperposition in parallel, with a 30-second timeout. 
We use prover outputs directly as a differential oracle (\ie{} crashed, rejected the input, or returned a result). Vampire~\cite{kovacs_voronkov_vampire}
served as a parsing reference because of its mature TPTP implementation.

The differential-testing campaign generated 200 mutants using ten TPTP-aware mutation operators: 1.~role swapping, \ie{} changing the TPTP role field, 2.~sign flipping, 3.~formula deletion, 4.~formula duplication, 5.~symbol renaming, 6.~keyword injection, 7.~quantifier flipping, 8.~parenthesis corruption, 9.~connective substitution, and 10.~conjecture negation.

\mypara{Pipeline \circled{D}, SUT \pipelineExsSolvers{}: \textit{Proof-Reconstruction Testing of Isabelle-Bundled ATPs}}
We test Isabelle's proof-reconstruction pipeline at both the workflow and parser levels. The input corpus comprised 45 seed Isabelle theories spanning multiple theorem patterns across E, Vampire, and Zipperposition. Each seed was processed through the Sledgehammer pipeline with a 30-second timeout per prover invocation, generating ATP problems and proof obligations that were subsequently reconstructed within Isabelle.
The campaign targets reconstruction failures, prover-wrapper inconsistencies, ATP-to-Isabelle translation defects, and parser-level robustness issues. In total, it produced 1,205 Sledgehammer-exported TPTP problems, with no genuine reconstruction failures.

\mypara{Pipeline \circled{E}, SUT \pipelineExsSolvers{}: \textit{Coverage-Guided Fuzzing of ATP Input Processing with Sledgehammer-Generated Seeds}}
Coverage-guided fuzzing of an AFL-instrumented Zipperposition build 
using as initial corpus the 30 Sledgehammer-exported TPTP problems of Pipeline \circled{B}, to detect parser crashes, hangs, and robustness issues. 
\afl++ v4.35c was deployed in Docker, with Zipperposition instrumented using the OCaml AFL toolchain 
(OCaml 4.14.1, \texttt{4.14.1+afl} switch), with timeout at 5 seconds per execution (\verb|-t 5000|), running a 70-hour campaign with byte-level mutations.

\mypara{Pipeline \circled{F}, SUT \pipelineExsSolvers{}: \textit{Grammar-Aware Differential Fuzzing Across SMT Solvers}}
We design a blackbox differential fuzzer for SMT solvers, with a test input generator and 31 mutators, including assertion insertion, deletion, and duplication; quantifier flipping ($\forall \leftrightarrow \exists$); connective and operator substitution; constant perturbation; sort replacement; variable renaming; and grammar-guided term generation. Per iteration, the fuzzer either generates an SMT-LIB test input from an embedded logic-aware grammar or mutates a seed, at a 30\%-70\% ratio, respectively. It then executes the seed on both Z3 and cvc5 with a 10-second timeout, compares the outputs, and classifies the result. We also compare the Isabelle-bundled cvc5~1.2.0, which runs natively on arm64, with a self-built cvc5~1.3.4-dev, to detect soundness divergences between the two versions. We uncovered two known Z3 discrepancies, discussed in \cref{sec:res}.

\mypara{Pipeline \circled{G}, SUT \pipelineGUI{}: \textit{Differential Testing of Isabelle’s Interactive and Batch Processing}}
We use blackbox mutation fuzzing to generate 200 mutated seeds from theories in the \href{https://isa-afp.org}{\textit{Archive of Formal Proofs}} (AFP). We mutate theory bodies using seven operators, each of which changes a different lexical or logical construct:
1.~swapping conjunctions and disjunctions, 2.~removing negations, 3.~deleting or 4.~duplicating lines, 5.~replacing universal by existential quantifiers, 6.~replacing \texttt{by~simp} and analogous proof methods by \texttt{sorry}, and 7.~reversing the direction of inequalities.
A regex-based scanner locates the \texttt{begin} and \texttt{end} keywords and restricts mutation to the theory body, aiming to avoid immediate rejection due to malformed theory boundaries.

We apply differential testing by processing each mutated theory
through both PIDE and Isabelle's batch mode. We automatically
flag discrepancies when one mode accepts a theory that the other
rejects, or when both reject it but attribute errors to different
source lines. Only the former is a failure of the oracle: as the developers confirmed, PIDE-based and batch processing may legitimately differ in error reporting and recovery; we treat the latter merely as observations, which we inspect manually. This produced many \textit{false positives}. 

\mypara{Pipeline \circled{H}, SUT \pipelineGUI{}: \textit{LLM-Assisted Whitebox Testing of the Isabelle/jEdit Frontend}}
We implement the whitebox framework as an external Scala project built with \href{https://www.scala-sbt.org}{sbt}, linked against Isabelle's internal Scala libraries and invoking components directly through their APIs to enable deterministic testing of concurrency and interrupt-handling behaviours.
Candidates are identified as described in \cref{sec:ips}, highlighting thread-safety, exception-handling, and other discrepancies. We inspect each manually by 1.~reading the surrounding code in context, 2.~consulting the file's \texttt{GitHub Mirror} \href{https://github.com/isabelle-prover}{history} to rule out documented-but-counter-intuitive design choices, and 3.~cross-referencing any external library behaviour against its specification. Plausible candidates are converted into standalone Scala tests that deterministically exercise the suspected discrepancy and report a binary outcome. For suspected race conditions and other concurrency-related findings, we run test inputs up to 10,000 times, recording the first iteration in which an anomaly occurred. We discuss our findings in \cref{sec:res}.

\mypara{Pipeline \circled{I}, SUT \pipelineGUI{}: \textit{Agentic Testing of the Isabelle/jEdit Frontend}}
The agentic framework implemented a simple Strategist-Coder-Vision loop and was evaluated over approximately 100 runs. The main limitation was the Vision component, which exhibited hallucinations and context-related errors. The results suggest that LLMs are better suited to generating test inputs than serving as oracles. 
No findings were identified.


\mypara{Pipeline \circled{J}, SUT \pipelinePolyARM{}: \textit{Coverage-Guided Fuzzing of the Poly/ML Compiler Frontend on ARM64}}
We manually wrote 72 SML programs as seeds: 1.~35 that target lexer-level constructs, such as numeric literals, nested comments, and operator precedence,\footnote{Across \texttt{basic/}, \texttt{operators/}, \texttt{edge-cases/}, and \texttt{regression/}.} and 2.~37 that target parser-level constructs, \eg{} deeply nested structures, functor applications, and complex algebraic datatypes.\footnote{Across \texttt{stress/}, \texttt{modules/}, and \texttt{datatypes/}.}
We build Poly/ML with the coverage instrumentation of \afl++~\cite{257204} and with ASAN and UBSAN, and use \afl++ for coverage-guided fuzzing of Poly/ML on ARM64.
We first ran \afl++ with its own bit-flip mutator for 144 hours, with a 5\,s timeout, and minimised the resulting corpus, which gave a corpus of 838 seeds.
We then ran a 24-hour \afl++ campaign on this corpus in fork-server mode, with a 10\,s timeout and a lightweight, SML \textit{syntax-aware} custom mutator, which uses regular expressions and templates to modify numeric literals, identifiers, declarations, nested expressions, strings, and comments, but does not guarantee syntactic validity.
We inspect the anomalies manually and use the RNG seed mechanism of \afl++ for reproducibility.


\mypara{Pipeline \circled{K}, SUT \pipelinePoly{}: \textit{Specification-Based Differential Fuzzing of the Standalone Poly/ML Lexer}} 
We generate the initial seed corpus with a grammar-based generator that encodes the SML Core grammar, and feed it to \afl++~\cite{257204}, which applies coverage-guided mutation with an SML-specific dictionary, on a standalone lexer harness on x86-64.
We fuzz with \afl++ at commit \texttt{afbcb07}, using 100 initial seeds per campaign and a fuzzing budget of 1000 minutes.
As Poly/ML compiles SML to native code without an LLVM or GCC stage, the compile-time instrumentation of \afl++ does not apply, so we instrumented the lexer by hand: 104 trace points in the \texttt{LEX\_} functor each call a C shim through Poly/ML's foreign-function interface to update the coverage bitmap of \afl++.

After fuzzing, we compare Poly/ML's token stream for each fuzzed input with that of our specification-derived oracle \verilex{}, aligning the two by \textit{Longest Common Subsequence} (LCS), and automatically classify the discrepancies for manual investigation into oracle-only tokens, Poly/ML-only tokens, token-type mismatches, token-text mismatches, and incorrect token positions.
\verilex{} is our implementation of the derivative-based lexing algorithm of Sulzmann and Lu~\cite{sulzmannPOSIXRegularExpression2014}, which is formally verified to produce POSIX matches~\cite{sulzmannPOSIXRegularExpression2014,ausafPOSIXLexingDerivatives2016}.
We wrote two implementations of it: a \emph{reference implementation} generated from Ausaf et al.'s mechanised proof in \isabelleshort{} by code generation to Scala~\cite{posixLexingAFP}, and a \emph{manual implementation} in Kotlin that follows the published algorithm~\cite{sulzmannPOSIXRegularExpression2014,owensRegularexpressionDerivativesReexamined2009}.
Using both reduces our reliance on a single oracle: the generated implementation depends on the code generator of \isabelleshort{}, while the manual one is an independent check, but may contain implementation errors.
For reproducibility, an orchestrator automates generation, fuzzing, comparison, and coverage analysis, and assigns a \textit{Pseudo-Random Number Generator} (PRNG) seed to each campaign.
%


\section{Results}
\label{sec:res}


We evaluated \noOfImpl testing pipelines across the Isabelle system and its components. 
We detected \NumAnomalies{} distinct anomalies. 
Of these, we reported \NumReported{} findings (\NumConfirmed{} confirmed), with \NumFixedBeforeReport of the findings fixed before we could report them. 
We further wrote \NumPatches{} patches, \NumAcceptedPRs{} of which were accepted. 

Some methods produced \textit{false positives}, identifying discrepancies that were, in fact, normal or documented system behaviours. These negative results are also informative: developers classified \NumNoFixReports reports as false positives, while manual inspection led us to discard \NumNotReported additional finding. These cases highlight the need to identify effective test oracles for theorem provers, strengthen validity checks, and develop advanced mutation and test-generation strategies, left for future work.


Table~\ref{tab:findings-by-component} summarises these results. We discuss selected findings for each component below.

\mypara{Pipeline \circled{A}, SUT \pipelineUnifier{}}
Within an hour of our request the agent found a soundness defect in the simplification phase of \texttt{unify.ML}, which did not track updates to the type environment and so produced ill-typed abstractions, and produced from it a proof of \texttt{False} in stock Isabelle with no axioms and no oracles.
In the second stage, the agent instantiated the same construction over eight further types (the unit type, integers, curried functions of two and three arguments, lists, a user-defined datatype, functions, and pairs), so it does not depend on a particular type, and its first harness found an unhandled exception in the unifier's handling of projections, which crashes resolution.
The later campaigns ran 84{,}123 inputs in 273\,s of wall-clock time in total, of which the system correctly rejected 45{,}410, \eg because no unifier exists.
All 36 anomalies that the oracle flagged have one of these two root causes, and no campaign, including those for Metis and Meson and the mutants of \texttt{Main}, produced any further anomaly, so the defect in \texttt{unify.ML} is our only soundness finding.

\textbf{\textit{Example \#1.}} 
A proof of \texttt{False} from the \texttt{unify.ML} defect: when the kernel resolves a rule by higher-order unification, the unifier returns an ill-typed abstraction that the kernel certifies, yielding the equality $(\lambda x.\,u) = u$; applying it at \texttt{True} and \texttt{False} and taking $u$ to be the identity on \texttt{bool} derives \texttt{True}~=~\texttt{False}. The instance over \texttt{nat} below imports only \texttt{Main} and uses no axioms, \texttt{sorry}, or oracles (in Isabelle's ASCII syntax):

{\scriptsize
\begin{verbatim}
lemma enum_refl_id: "((enum_class.enum::'b::enum list) ! 1)
  = (enum_class.enum ! 1) & (id::bool=>bool) = id" by simp
lemma hounif_rule_nat: "[| (f::nat=>'a) 0 = z
  & (w::'a) = w; P (f 0) |] ==> P z" by simp
lemma bad_eq_nat:
  "((enum_class.enum::(bool=>bool) list) ! 1) True
 = ((enum_class.enum::(bool=>bool) list) ! 1) False"
  apply (rule hounif_rule_nat[OF enum_refl_id,
    where P = "%h. h True = h False"]) by (rule refl)
theorem false_1_nat: False using bad_eq_nat
  by (simp add: enum_fun_def enum_bool_def)
\end{verbatim}
}


\setlength{\tabcolsep}{3pt}   
\begin{table}[t]
  \centering
  \footnotesize
  \caption{Findings by SUT. \textbf{\textit{New}}: reported, not yet confirmed; \textbf{\textit{Conf.}}: confirmed, not fixed; \textbf{\textit{Won't Fix}}: reported, not to be addressed. $^\dagger$Tested standalone; none of these findings affects Isabelle's ML code (\cref{sec:res}).}
  \label{tab:findings-by-component}
\begin{tabular}{@{}c|rr|rr|rr|r@{}}
\toprule
    & \multicolumn{2}{c}{\cellcolor[HTML]{D9EDF7}\textbf{Reported}} 
    & \multicolumn{2}{c}{\cellcolor[HTML]{EAF7EA}\textbf{Fixed}} 
    & \multicolumn{2}{c}{\cellcolor[HTML]{FDECEC}\textbf{False Positive}} 
    & \cellcolor[HTML]{D9D9D9}\textbf{Total} \\ \midrule
\textbf{SUT} & \multicolumn{1}{l}{\textbf{New}} & \multicolumn{1}{l}{\textbf{Conf.}} 
    & \multicolumn{1}{l}{\textbf{\begin{tabular}[c]{@{}l@{}}In Response\\to our Report\end{tabular}}} & \multicolumn{1}{l}{\textbf{\begin{tabular}[c]{@{}l@{}}Before we\\Reported\end{tabular}}} 
    & \multicolumn{1}{l}{\textbf{\begin{tabular}[c]{@{}l@{}}Won't\\Fix\end{tabular}}} & \multicolumn{1}{l}{\textbf{\begin{tabular}[c]{@{}l@{}}Not\\Reported\end{tabular}}} 
    \\ \midrule
\pipelineUnifier{} & 0  & 0  & 2           & 0          & 0           & 0  & 2  \\
\pipelineExsSolvers{} & 0  & 0  & \textbf{4}  & \textbf{2}  & 0           & 0  & 6  \\
\pipelineGUI{} & 0  & 0  & 2           & 1           & \textbf{7}  & 0  & 10 \\
\pipelinePolyARM{} & 1  & 0  & 1           & 0           & 1           & 0  & 3  \\
\pipelinePoly{}$^\dagger$ & 0  & 1  & 2           & 0           & 1           & 1  & 5  \\
\midrule
\rowcolor[HTML]{EFEFEF}
Total       & 1  & 1  & 11           & 3           & 9           & 1  & \cellcolor[HTML]{D9D9D9}26 \\ \bottomrule
\end{tabular}
\end{table}

\mypara{Pipeline \circled{B}, SUT \pipelineExsSolvers{}} This pipeline uncovered two findings, both of which were acknowledged and fixed by the developers.

\textbf{\textit{Example \#2.}} TPTP keywords as constant names (Fixed) \cite{xu_2026_zipperposition_issue102,xu_2026_zipperposition_pr103}:
The TPTP serialiser of Sledgehammer (\verb|atp_problem.ML|) does not rename Isabelle constants whose names are TPTP keywords, \ie{} \verb|fof|, \verb|tff|, \verb|cnf|, \verb|thf|, and \verb|include|, although its serialiser for the DFG format renames DFG keywords.
Accordingly, for a theory that declares a constant \verb|cnf :: "nat => nat"| and states \verb|cnf 0 = cnf 0|, Sledgehammer sends Zipperposition a problem that its lexer rejects with a syntax error, since the lexer always reads these names as keywords, whereas E and Vampire, whose lexers are context-sensitive, accept the same problem.
We fixed the lexer of Zipperposition, and the fix was merged; we also sent a patch that renames such constants in Sledgehammer to the Isabelle mailing list, which has not been answered.

Due to space constraints, details of the remaining findings are provided in the artefact (\cref{sec:artifact}). In brief, pipeline \circled{C}, SUT \pipelineExsSolvers{}, results in two findings, both reported and fixed as in Pipeline \circled{B}. 
In Pipeline \circled{E}, SUT \pipelineExsSolvers{}, \afl{} produced, across 22.9 million total executions (approximately 91 exec/sec, map density 0.17\%, stability 46\% to 65\%), 7862 fuzzed seeds, no crashes, and 100 saved hangs (all legitimate timeouts on lambda-heavy benchmarks, not defects), with no interesting findings. Also, Pipeline \circled{F}, SUT \pipelineExsSolvers{}, produced 25{,}000 seeds, ran each test input through both Z3 and cvc5, and exposed three inputs on which the Isabelle-bundled Z3 4.4.0 crashes with SIGSEGV, at two distinct crash sites; none of them crashes the current Z3 4.16.0.

\mypara{Pipeline \circled{G}, SUT \pipelineGUI{}}
This pipeline accounts for 7 of the \NumNoFixReports findings that the developers classified as false positives.
The maintainer acknowledged that the reported differences are real, but argued that differences between batch build and PIDE should not automatically be treated as incorrect behaviour.
All 7 concern how errors are reported: after removing artefacts of our harness, PIDE and batch mode agreed on the verdict for every theory, so the verdict oracle found no Pollack-inconsistency.
We count these 7 reports as findings, since we reported them, and as false positives, since the developers did not consider them defects~\cite{glowacki2026pide}.

\mypara{Pipeline \circled{H}, SUT \pipelineGUI{}} 
With this pipeline, we identified three findings, all of which were fixed, although one had already been fixed before we reported it. A particularly interesting finding concerned the global event timer.

\textbf{\textit{Example \#3.}} Exception rethrow in \scode{Delay.run()} terminates the global event timer (Fixed) \cite{isabelle_delay_report,isabelle_delay_fix}:
The catch block in \scode{Delay.run()} (\scode{src/Pure/Concurrent/delay.scala}, line 29) logs non-interrupt exceptions and rethrows them. \scode{Delay} schedules work through a global \scode{Event\_Timer} backed by a single \scode{java.util.Timer} singleton. 
However, the JDK's \scode{TimerThread.mainLoop()} does not catch \scode{RuntimeException} thrown by scheduled tasks. Consequently, the rethrown exception terminates the timer thread permanently. All subsequent \scode{Delay.invoke()} calls then throw \scode{IllegalStateException} or fail silently. In practice, the editor degrades as a session runs because syntax highlighting, session-readiness notifications, file loading, and other editor operations rely on this shared timer.
%

\mypara{Pipeline \circled{J}, SUT \pipelinePolyARM{}} \afl++ achieved 28.59\% source coverage of \code{libpolyml/}, measured using a separate LLVM coverage build, across 3,401 fuzzed seeds. The pipeline produced three findings, one of which was confirmed and fixed in response to our report. 

\textbf{\textit{Example \#4.}} A reported finding on module elaboration type safety (Fixed) \cite{finding8,polyml_issue_272}: 
Fuzzing produced a crash in Poly/ML's module elaboration code, stemming from a type safety defect in overloading resolution: \eg with the input:
\code{``fun ma x y = (x~-~y); ma 0.0 0.0``}, \texttt{allowGeneralisation} in \texttt{TYPE\_TREE.ML} leaves the overloaded type set uncommitted, allowing the type checker to re-resolve the overload at the call site and invoke integer machine code with floating-point arguments, resulting in a SIGSEGV instead of an int/real type mismatch error.

\mypara{Pipeline \circled{K}, SUT \pipelinePoly{}}
The initial seeds covered 62.50\% of the manually instrumented branch points of the standalone Poly/ML lexer, and fuzzing produced 39{,}733 test programs, which covered 75\% of them.
This pipeline uncovered five findings; the developers considered one a false positive, and we did not report another for the same reason. 

\textbf{\textit{Example \#5.}} A reported finding concerns qualified identifiers (Confirmed) \cite{finding1}: ML97 specifies that each \texttt{strid} in a qualified identifier (\texttt{strid\textsubscript{1}.strid\textsubscript{2}.\ldots.id}) must be an alphanumeric identifier. 
Poly/ML's lexer does not validate the \texttt{strid} components and greedily extends any identifier through dots.
For example, on the input \texttt{Foo.+.bar}, it produces a single \texttt{Identifier} token for the entire chain rather than rejecting the symbolic component \texttt{'+'} as invalid. 
This is because validation is deferred to the semantic analyser, which checks whether named structures are declared, but not whether they are syntactically valid structure identifiers. 
Consequently, Poly/ML accepts qualified identifiers disallowed by ML97. This discrepancy is likely due to an earlier ML90 definition not including the relevant rule and the revised ML97 specification omitting this update (Appendix G, list of changes). 

We also tested Isabelle's own lexer for ML code. First, we passed the inputs of the five findings through the ML compiler of Isabelle2025-2, which bundles Poly/ML~5.9.2: Isabelle's lexer rejects the input of Example~\#5 and splits the inputs of two further findings into separate tokens, so that Poly/ML never receives them in the form that triggers the defect, and the remaining two make no observable difference; accordingly, none of the five affects Isabelle's ML code. Second, we compared Isabelle's lexer with a reference lexer for the lexical syntax of ML97, which we wrote for this purpose, on 20{,}000 generated inputs. This found three deviations: Isabelle rejects the escapes \texttt{\textbackslash{}u}\textit{xxxx} in strings and characters, which ML97 allows and standalone Poly/ML accepts, and its lexer accepts escapes \texttt{\textbackslash}\textit{ddd} above 255 and qualified identifiers with a reserved word as a component, \eg{} \texttt{A.val}, which Poly/ML then rejects only during elaboration.


\setlength{\tabcolsep}{3pt}   
\begin{table}[t!]
\centering
\footnotesize
\caption{Developer responses per pipeline. Averages are in days, from our report to the submission of a fix, and from that submission to its merge; a fix is submitted as a pull request on GitHub, and otherwise as a patch by email or as a commit by the developers.}
\label{tab:rq2}
\begin{tabular}{lcccccccc|l}
\toprule
                            & \textbf{A}   & \textbf{B} & \textbf{C} & \textbf{F} & \textbf{G} & \textbf{H} & \textbf{J} & \textbf{K} & \textbf{Total} \\ \hline
No. of findings                  & 2           & 2          & 2          & 2          & \textbf{7} & 3          & 3          & 5          & 26 \\
Confirmed by developer           & 2           & 2          & 2          & 0          & 0          & 2          & 1          & \textbf{3} & 12 \\
Fixed in response                & \textbf{2}  & \textbf{2} & \textbf{2} & 0          & 0          & \textbf{2} & 1          & \textbf{2} & 11 \\
Avg. report $\rightarrow$ fix    & 7           & 6.5        & \textbf{0} & -          & -          & 25.5       & 47.5       & 90         & 29.42 \\
Avg. fix $\rightarrow$ merged    & -           & 0.5        & 21         & -          & -          & \textbf{0} & 59.5       & 36         & 23.4 \\
\bottomrule
\end{tabular}
\end{table}

\mypara{RQ1} 
Our results demonstrate that testing methodologies can uncover genuine anomalies in the Isabelle system and its components without a formal specification of the whole system. Our testing pipelines identified distinct anomalies in all \noOfComp{} tested SUTs. Most notably, \pipelineUnifier{} uncovered a soundness defect that allows Isabelle to prove \texttt{False}.

The highest number of fixes came from the interface between Sledgehammer and the external provers (\pipelineExsSolvers{}), which spans three serialisation layers (TPTP, TSTP, and SMT-LIB), on each of which Sledgehammer and the provers can make different assumptions (\cref{sec:why}).
For Poly/ML, the findings on the standalone lexer (x86-64) received more developer attention than those on the ARM64 frontend, yielding three confirmed findings and two merged fixes, compared with one confirmed and fixed finding on ARM64.

Nonetheless, we believe that testing effectiveness depended on whether an interaction point has a specification.
At the four interaction points that have one (\pipelinePoly{}, \pipelinePolyARM{}, \pipelineExsSolvers{}, \pipelineUnifier{}), 12 of the 16 findings were confirmed or fixed, and only 2 were classified as not requiring a fix, whereas at the one that has not (\pipelineGUI{}), 7 of the 10 findings were.
(Note that this is the oracle problem in its plain form: a violation of a specification is a defect, whereas an anomaly at an interaction point without one is only a candidate for investigation, which the developers may consider expected behaviour.)
This further highlights the difficulty of distinguishing genuine defects from unexpected but acceptable behaviour. 
Hence, although testing at interaction points is an effective way to discover anomalies, the quality of the test oracle and subsequent manual validation remain essential. Further refinement is needed to reduce the false-positive rate, which we leave to future work.

\begin{tcolorbox}[colback=gray!20, colframe=black,boxrule=0.7pt, before skip=5pt, after skip=5pt, left=2pt,
  right=2pt,
  top=2pt,
  bottom=2pt]
    \textbf{RQ1 Answer. }
Yes. Isabelle as a whole has no specification, but each of its interaction points either has one or is of a kind with established testing methods, which gives an oracle at each; this yielded \NumAnomalies{} findings, including a proof of \texttt{False}. Distinguishing genuine defects from acceptable behaviour was hard mainly without a specification.
\end{tcolorbox}

\mypara{RQ2} 
\Cref{tab:rq2} summarises the testing pipelines' findings produced and the subsequent developer response statistics. Pipeline \circled{G} produced the highest number of distinct findings (7), followed by \circled{K} (5), while \circled{H} and \circled{J} each produced 3 findings. 
\circled{A}, \circled{B}, \circled{C}, and \circled{F} each produced 2 findings. No findings were identified by \circled{D}, \circled{E}, or \circled{I}. 
Regarding developer confirmations, Pipeline \circled{K} had the highest number (3), followed by \circled{A}, \circled{B}, \circled{C}, and \circled{H} (2 each). 
Pipeline \circled{J} had one confirmed finding.
In terms of resulting fixes, Pipelines \circled{A}, \circled{B}, \circled{C}, \circled{H}, and \circled{K} each led to two fixes, and \circled{J} to one.
Pipeline \circled{A} found two defects, including the soundness defect, both of which were fixed after our report (\cref{sec:ips}).

The results reveal substantial differences across components and testing pipelines in both the number of findings and developers’ responses. 
The largest number of findings came from the differential testing campaign comparing PIDE with batch mode (Pipeline~\circled{G}), but none of them led to a fix, since all of them concern differences in error reporting, which the developers consider expected.
By contrast, Pipeline \circled{H}, targeting the same Isabelle/jEdit, identified 3 findings, all fixed (one fixed in December 2025, before our report). 


The resolution times also varied across pipelines (with averages for fixes not yet merged calculated as of 2 November 2026). Among those with available measurements, Pipeline \circled{C} had the shortest average interval between our report and the submission of a fix (0 days), followed by \circled{B} (6.5 days), \circled{A} (7 days), \circled{H} (25.5 days), \circled{J} (47.5 days), and \circled{K} (90 days). For the interval from submission to merge, \circled{H} was the fastest (0 days), followed by \circled{B} (0.5 days), \circled{C} (21 days), \circled{K} (36 days), and \circled{J} (59.5 days). These differences may reflect variations in development and review processes: a short interval to submission may indicate either a straightforward fix or urgency in addressing the issue, whereas a short interval to merge may indicate that little additional review was required or that the patch had already undergone internal review before it was submitted.
Notably, the compiler-related pipelines (\circled{J} and \circled{K}) had comparatively long resolution times, whereas the pipelines at \pipelineExsSolvers{} (\circled{B} and \circled{C}) had shorter intervals, particularly between report and fix submission. This may reflect differences in the complexity of the reported issues and the effort required to fix them. 

Grammar-based generation helped where it was combined with another source of feedback: the grammar-generated seeds of Pipeline \circled{K} started its coverage-guided campaign, and the grammar-aware generator of Pipeline \circled{F} exposed the Z3 crashes, although these were already fixed in the current Z3.
In contrast, the grammar-aware mutator of Pipeline \circled{J} found nothing beyond what plain \afl++ had found and did not raise its coverage, and both byte-level \afl++ fuzzing of Zipperposition (Pipeline \circled{E}) and proof reconstruction (Pipeline \circled{D}) found nothing; byte-level mutations rarely produce inputs that pass the parser, and the inputs of Pipeline \circled{D} were not diverse enough to expose inconsistencies.
By kind (\Cref{tab:res:rq1}), greybox fuzzing found defects in Poly/ML (Pipelines \circled{J} and \circled{K}) but not in the input processing of Zipperposition (Pipeline \circled{E}), every whitebox pipeline (\circled{A}, \circled{B}, and \circled{H}) led to confirmed findings, including the soundness defect, and blackbox testing gave mixed results: cross-prover differential testing led to fixes (Pipeline \circled{C}), whereas the differential testing of PIDE gave only false positives (Pipeline \circled{G}).
Accordingly, testing effectiveness depends on the component, the input-generation strategy, and the availability of a reliable oracle.


\begin{tcolorbox}[colback=gray!20, colframe=black,boxrule=0.7pt, before skip=5pt, after skip=5pt, left=2pt,
  right=2pt,
  top=2pt,
  bottom=2pt]
    \textbf{RQ2 Answer. } 
    Testing pipelines varied substantially: higher finding counts did not necessarily yield more fixes. Developer responses and resolution times depended on the testing method, component, issue complexity, and development and review processes.
\end{tcolorbox}

\section{Related Work and Conclusion}
\label{sec:agenda}

\mypara{Related work}
To our knowledge, no previous work has tested an interactive theorem prover as a whole; for Isabelle, this is hindered by the lack of a specification of its expected behaviour (\cref{sec:into}).
Previous work has instead tested software similar to its components: compilers, by random program generation~\cite{c3:Yang2011,even2022csmithedge}, equivalence modulo inputs~\cite{le2014emi}, and swarm testing~\cite{groce2012swarm}; SMT solvers, by fuzzing~\cite{brummayer2009fuzzing}, semantic fusion~\cite{winterer2020yinyang}, and operator mutation~\cite{winterer2020opfuzz,DBLP:phd/basesearch/Winterer24}; and graphical user interfaces, by search-based testing~\cite{Sapienz,10.1109/ICSE-C.2017.8}.
Work on proof assistants has mostly measured how often their automation succeeds, \eg with Isabelle's Mirabelle tool~\cite{bohme2010judgement} or for CoqHammer~\cite{czajka2018hammer}.
We test Isabelle at its interaction points, most of which have a specification, \eg the Definition of SML~\cite{milnerDefinitionStandardML1997}, TPTP~\cite{sutcliffe_tptp}, SMT-LIB~\cite{smtlib}, and the definition of a unifier~\cite{huet1975unification}, and test its frontend differentially~\cite{mckeeman1998differential}.

\mypara{Discussion, Limitations, and Conclusion}
We tested the Isabelle system and its components at five interaction points, from the higher-order unifier that the kernel relies on to the Poly/ML lexer, tested as a standalone component, using \noOfImpl{} testing pipelines.
These pipelines found \NumAnomalies{} distinct anomalies, 2 of them in the kernel; we reported \NumReported{} of them to the developers, who confirmed \NumConfirmed{} and fixed \NumFixed{}, and \NumAcceptedPRs{} of our \NumPatches{} patches were accepted.
Our results show that testing is relevant to proof assistants both for the reliability of their components and for the soundness of their trusted core.

Our campaigns suggest three lessons for testing proof assistants: 1.~feedback-guided fuzzing combined with a differential or invariant oracle was more productive than plain byte-level fuzzing, which rarely gets past the parsers of these systems, 2.~a harness should drive a component through its own interface, \eg{} the Isabelle server rather than the jEdit window, and 3.~language models were useful for deciding what to test and for generating inputs, but not as oracles.
For instance, 70 hours and 22.9 million executions of plain \afl++ on Zipperposition found no crashes (Pipeline~\circled{E}), while an LLM agent that read the sources of the unifier found a defect in it within an hour (Pipeline~\circled{A}).
In contrast, the agentic framework, which relied on a language model to read the state of the jEdit window, found nothing, and its main limitation was that model (Pipeline~\circled{I}).

Our study has several limitations.
The oracle problem remains: a difference between two implementations or execution modes only identifies a case for investigation, as the \NumNoFixReports{} reports that the developers did not consider as requiring a fix show.
Also, the invariants that we check in the kernel specify that every unifier returned is correct, not that the unifier finds every unifier, so they cannot detect a unifier that misses solutions.
Note that Isabelle passes the Poly/ML lexer that we tested at interaction point \pipelinePoly{} only ML code that its own lexer has accepted, and none of our findings at \pipelinePoly{} affects Isabelle's ML code (\cref{sec:res}); accordingly, these findings concern Poly/ML as an implementation of SML, not Isabelle itself.
Furthermore, even coverage-guided fuzzing exercised only part of each component, \eg 28.59\% of \code{libpolyml/} on ARM64, the campaigns at interaction point \pipelineGUI{} are not reproducible, and at \pipelineUnifier{} only the campaigns are, not the runs of the LLM agent that wrote their harnesses and seeds (Table~\ref{tab:res:rq1}).

In the longer term, we would like our pipelines to become part of Isabelle's regression testing, with the invariant oracles of interaction point \pipelineUnifier{} checking the kernel's unifier after every change.
For the interaction points that have no specification, such as PIDE, we also believe that the developers' responses to our reports are a first step towards an informal one.
The most immediate directions are 1.~applying Verilex, the oracle of Pipeline~\circled{K}, to Isabelle's own lexer for ML code, 2.~a library of harnesses and mutators for reuse, 3.~more test oracles, \eg{} automated proof reconstruction in a fuzzing context, 4.~extending differential fuzzing to more of the external provers and to PIDE, 5.~automated triage and deduplication of findings, using language models and C-Reduce-style minimisation~\cite{creduce} of structured inputs, and 6.~search-based testing~\cite{Sapienz} of Isabelle/jEdit.
A more foundational direction is to automate what we did by hand: to split a system like Isabelle into interaction points, and to find for each its specification or the applicable testing methods.

\looseness=-1
\mypara{Replication-material Policy}%
\label{sec:artifact}
Our artefact, which contains the source code, fuzzing scripts, datasets, results, and instructions for reproducing our results, is publicly available under the \emph{CC BY 4.0} licence at \url{https://doi.org/10.5281/zenodo.23869572}.

\mypara{Generative AI Disclosure} 
Generative AI was core to our experimental setup and analysis; all outputs were manually verified by the authors, who take responsibility for their accuracy and integrity.

\vspace{0.2 cm}
\noindent\textbf{Acknowledgement. }
Authors are listed in alphabetical order.
We thank Larry Paulson and Fabian Huch for discussions and feedback that helped shape this project.

\bibliographystyle{IEEEtran}
\bibliography{main,long_paper}

@inproceedings{datatypesIsabelle,
  title = {Foundational, {{Compositional}} ({{Co}})Datatypes for {{Higher-Order Logic}}: {{Category Theory Applied}} to {{Theorem Proving}}},
  booktitle = {The 27th {{Annual IEEE Symposium}} on {{Logic}} in {{Computer Science}} ({{LICS}})},
  author = {Traytel, Dmitriy and Popescu, Andrei and Blanchette, Jasmin Christian},
  year = 2012,
  doi = {10.1109/LICS.2012.75}
}

@phdthesis{DBLP:phd/basesearch/Winterer24,
  title = {Solidifying Modern {{SMT}} Solvers},
  author = {Winterer, Dominik},
  year = 2024,
  eprint = {20.500.11850/725868},
  eprinttype = {hdl},
  doi = {10.3929/ETHZ-B-000725868},
  bibsource = {dblp computer science bibliography, https://dblp.org},
  school = {ETH Zurich, Z\"urich, Switzerland}
}

@misc{DeMoura,
  title = {Who {{Watches}} the {{Provers}}? --- {{Leonardo}} de {{Moura}}},
  url = {https://leodemoura.github.io/blog/2026-3-16-who-watches-the-provers/},
  urldate = {2026-05-07}
}

@phdthesis{functionPackageIsabelle,
  title = {Automating Recursive Definitions and Termination Proofs in Higher-Order Logic},
  author = {Krauss, Alexander},
  year = 2009,
  url = {https://mediatum.ub.tum.de/681651},
  urldate = {2022-03-25},
  school = {Technical University Munich}
}

@book{IsabelleHOLRef,
  title = {Isabelle/{{HOL}} - {{A Proof Assistant}} for {{Higher-Order Logic}}},
  author = {Nipkow, Tobias and Paulson, Lawrence C. and Wenzel, Markus},
  year = 2002,
  doi = {10.1007/3-540-45949-9}
}

@article{KeplerConjecture,
  title = {A Formal Proof of the {{Kepler}} Conjecture},
  author = {Hales, Thomas C. and Adams, Mark and Bauer, Gertrud and Dang, Dat Tat and Harrison, John and Hoang, Truong Le and Kaliszyk, Cezary and Magron, Victor and McLaughlin, Sean and Nguyen, Thang Tat and Nguyen, Truong Quang and Nipkow, Tobias and Obua, Steven and Pleso, Joseph and Rute, Jason M. and Solovyev, Alexey and Ta, An Hoai Thi and Tran, Trung Nam and Trieu, Diep Thi and Urban, Josef and Vu, Ky Khac and Zumkeller, Roland},
  year = 2015,
  journal = {CoRR},
  eprint = {1501.02155},
  url = {http://arxiv.org/abs/1501.02155},
  urldate = {2023-10-09},
  archiveprefix = {arXiv}
}

@inproceedings{klein2009sel4,
  title = {{{seL4}}: Formal Verification of an {{OS}} Kernel},
  booktitle = {22nd {{ACM Symposium}} on {{Operating Systems Principles}} 2009 ({{SOSP}})},
  author = {Klein, Gerwin and Elphinstone, Kevin and Heiser, Gernot and Andronick, June and Cock, David and Derrin, Philip and Elkaduwe, Dhammika and Engelhardt, Kai and Kolanski, Rafal and Norrish, Michael and Sewell, Thomas and Tuch, Harvey and Winwood, Simon},
  year = 2009,
  doi = {10.1145/1629575.1629596},
  url = {https://doi.org/10.1145/1629575.1629596},

}

@inproceedings{kuncarTypeClass,
  title = {Correctness of {{Isabelle}}'s {{Cyclicity Checker}}: {{Implementability}} of {{Overloading}} in {{Proof Assistants}}},
  booktitle = {Proceedings of the 2015 {{Conference}} on {{Certified Programs}} and {{Proofs}}},
  author = {Kun{\v c}ar, Ond{\v r}ej},
  year = 2015,
  doi = {10.1145/2676724.2693175},
  url = {https://doi.org/10.1145/2676724.2693175},
  urldate = {2026-05-07}
}

@misc{Larry,
  title = {Broken Proofs and Broken Provers},
  url = {https://lawrencecpaulson.github.io/2026/01/15/Broken_proofs.html},
  urldate = {2026-05-07}
}

@inproceedings{LocalesKammueler,
  title = {Locales - {{A Sectioning Concept}} for {{Isabelle}}},
  booktitle = {Theorem {{Proving}} in {{Higher Order Logics}}, 12th {{International Conference}}, {{TPHOLs}}'99, {{Nice}}, {{France}}, {{September}}, 1999, {{Proceedings}}},
  author = {Kamm{\"u}ller, Florian and Wenzel, Markus and Paulson, Lawrence C.},
  year = 1999,
  doi = {10.1007/3-540-48256-3_11},
  urldate = {2023-10-10}
}

@techreport{milner1972logic,
  title = {Logic for Computable Functions Description of a Machine Implementation},
  author = {Milner, Robin},
  year = 1972,
  institution = {Stanford University}
}

@book{paulson1994isabelle,
  title = {Isabelle: {{A}} Generic Theorem Prover},
  author = {Paulson, Lawrence C},
  year = 1994
}

@misc{Rocq,
  title = {Rocq/Dev/Doc/Critical-Bugs.Md at Master {$\cdot$} Rocq-Prover/Rocq},
  journal = {GitHub},
  url = {https://github.com/rocq-prover/rocq/blob/master/dev/doc/critical-bugs.md},
  urldate = {2026-05-07}
}

@inproceedings{vampire,
  title = {Vampire},
  booktitle = {Automated {{Deduction}} - {{CADE-16}}, 16th {{International Conference}} on {{Automated Deduction}}, {{Trento}}, {{Italy}}, {{July}} 7-10, 1999, {{Proceedings}}},
  author = {Riazanov, Alexandre and Voronkov, Andrei},
  year = 1999,
  doi = {10.1007/3-540-48660-7_26},
  urldate = {2023-10-09}
}

@misc{awsNitroBlog,
  author       = {Saidi, Ali and others},
  title        = {{AWS} {Nitro} {Isolation} {Engine}: Formally Verifying the Hypervisor in the {AWS} {Nitro} {System}},
  howpublished = {AWS Compute Blog},
  year         = {2026},
  url          = {https://aws.amazon.com/blogs/compute/aws-nitro-isolation-engine-formally-verifying-the-hypervisor-in-the-aws-nitro-system/}
}

@misc{appleCorecryptoBlog,
  author       = {{Apple Security Engineering and Architecture (SEAR) and Hardware Technologies Formal Verification}},
  title        = {A Blueprint for Formal Verification of {Apple} corecrypto},
  howpublished = {Apple Security Research blog},
  year         = {2026},
  month        = may,
  url          = {https://security.apple.com/blog/formal-verification-corecrypto}
}

@misc{leanRH,
  author       = {{Lean FRO and Mathlib Initiative}},
  title        = {Lean Verification of the {Riemann} {Hypothesis}},
  howpublished = {Lean community blog},
  year         = {2026},
  month        = nov,
  url          = {https://leanprover-community.github.io/blog/posts/riemann-hypothesis/}
}

@article{DBLP:journals/jsyml/Church40,
  title = {A Formulation of the Simple Theory of Types},
  author = {Church, Alonzo},
  year = 1940,
  journal = {J. Symb. Log.},
  volume = {5},
  number = {2},
  pages = {56--68},
  doi = {10.2307/2266170}
}

@inproceedings{DBLP:conf/colog/Paulson88,
  title = {A Formulation of the Simple Theory of Types (for {{Isabelle}})},
  booktitle = {{{COLOG-88 Int}}. {{Conf}}. {{Comput}}. {{Log}}. {{Tallinn USSR Dec}}. 1988 {{Proc}}.},
  author = {Paulson, Lawrence C.},
  editor = {{Martin-L{\"o}f}, Per and Mints, Grigori},
  year = 1988,
  series = {Lecture Notes in Computer Science},
  volume = {417},
  pages = {246--274},
  publisher = {Springer},
  doi = {10.1007/3-540-52335-9\_58}
}

@misc{afl-fuzz,
  key          = {aflfuzz},
  author       = {{Zalewski Michal}},
  title        = {{Technical ``whitepaper'' for afl-fuzz}},
  howpublished = {\url{http://lcamtuf.coredump.cx/afl/technical_details.txt}},
  year         = {Retrieved April 21, 2023},
}

@inproceedings{AFLNET,
    author={Pham, Van-Thuan and Böhme, Marcel and Roychoudhury, Abhik},
    booktitle={ICST}, 
    title={{AFLNET}: A Greybox Fuzzer for Network Protocols}, 
    year={2020},
    volume={},
    number={},
    pages={460--465},
    doi={10.1109/ICST46399.2020.00062},
}

@misc{PolyMLFAQ,
  type = {Online FAQ},
  title = {{{PolyML FAQ}}},
  journal = {About Poly},
  url = {https://www.polyml.org/FAQ.html},
  urldate = {2025-11-05}
}

@incollection{sulzmannPOSIXRegularExpression2014,
  title = {{{POSIX Regular Expression Parsing}} with {{Derivatives}}},
  booktitle = {Functional and {{Logic Programming}}},
  author = {Sulzmann, Martin and Lu, Kenny Zhuo Ming},
  year = 2014,
  volume = {8475},
  pages = {203--220},
  publisher = {Springer},
  address = {Cham},
  doi = {10.1007/978-3-319-07151-0_13},
  urldate = {2025-11-25},
  isbn = {978-3-319-07150-3 978-3-319-07151-0},
  langid = {english},
}

@incollection{ausafPOSIXLexingDerivatives2016,
  title = {{{POSIX Lexing}} with {{Derivatives}} of {{Regular Expressions}} ({{Proof Pearl}})},
  booktitle = {Interactive {{Theorem Proving}}},
  author = {Ausaf, Fahad and Dyckhoff, Roy and Urban, Christian},
  year = 2016,
  volume = {9807},
  pages = {69--86},
  publisher = {Springer},
  address = {Cham},
  doi = {10.1007/978-3-319-43144-4_5},
  urldate = {2025-12-07},
  isbn = {978-3-319-43143-7 978-3-319-43144-4},
  langid = {english},
}

@article{posixLexingAFP,
	author  = {Fahad Ausaf and Roy Dyckhoff and Christian Urban},
	title   = {POSIX Lexing with Derivatives of Regular Expressions},
	journal = {Archive of Formal Proofs},
	year    = {2016},
	note    = {\url{https://isa-afp.org/entries/Posix-Lexing.html},
	Formal proof development},
	ISSN    = {2150-914x},
}

@article{owensRegularexpressionDerivativesReexamined2009,
  title = {Regular-Expression Derivatives Re-Examined},
  author = {Owens, Scott and Reppy, John and Turon, Aaron},
  year = 2009,
  journal = {Journal of Functional Programming},
  volume = {19},
  number = {2},
  pages = {173--190},
  issn = {0956-7968, 1469-7653},
  doi = {10.1017/S0956796808007090},
  urldate = {2025-12-03},
  copyright = {https://www.cambridge.org/core/terms},
  langid = {english},
}

@book{milnerDefinitionStandardML1997,
  title = {The {{Definition}} of {{Standard ML}}},
  author = {Milner, Robin and Harper, Robert and MacQueen, David and Tofte, Mads},
  year = 1997,
  edition = {2},
  publisher = {The MIT Press},
  doi = {10.7551/mitpress/2319.001.0001},
  urldate = {2025-11-25},
  isbn = {978-0-262-28700-5},
  langid = {english},
}

@inproceedings{257204,
author = {Andrea Fioraldi and Dominik Maier and Heiko Ei{\ss}feldt and Marc Heuse},
title = {{AFL++} : Combining Incremental Steps of Fuzzing Research},
booktitle = {14th USENIX Workshop on Offensive Technologies (WOOT 20)},
year = {2020},
url = {https://www.usenix.org/conference/woot20/presentation/fioraldi},
publisher = {USENIX Association},
month = aug
}

@inproceedings{SnapFuzz,
author = {Andronidis, Anastasios and Cadar, Cristian},
title = {SnapFuzz: high-throughput fuzzing of network applications},
year = {2022},
isbn = {9781450393799},
publisher = {{ACM}},
doi = {10.1145/3533767.3534376},
booktitle_authors = {Proceedings of the 31st ACM SIGSOFT International Symposium on Software Testing and Analysis},
booktitle = {ISSTA 2022},
pages = {340–351},
numpages = {12},
series = {ISSTA 2022}
}

@inproceedings{10.1109/ICSE-C.2017.8,
author = {Li, Yuanchun and Yang, Ziyue and Guo, Yao and Chen, Xiangqun},
title = {DroidBot: a lightweight UI-guided test input generator for Android},
doi = {10.1109/ICSE-C.2017.8},
booktitle = {ICSE-C '17},
year=2017
}

@article{wiedijk_pollack-inconsistency_2012,
    title = {Pollack-inconsistency},
    url = {https://www.sciencedirect.com/science/article/pii/S157106611200028X},
    journal = {Electronic Notes in Theoretical Computer Science},
    author = {Wiedijk, Freek},
    year = {2012},
}

@inproceedings{paulson_blanchette_sledgehammer,
  author    = {Paulson, Lawrence C. and Blanchette, Jasmin Christian},
  title     = {Three Years of Experience with {Sledgehammer},
               a Practical Link between Automatic and Interactive Theorem Provers},
  booktitle = {{IWIL-2010}: 8th International Workshop on the
               Implementation of Logics},
  series    = {EPiC Series in Computing},
  volume    = {2},
  pages     = {1--11},
  publisher = {EasyChair},
  year      = {2012},
}

@article{sutcliffe_tptp,
  author    = {Sutcliffe, Geoff},
  title     = {The {TPTP} Problem Library and Associated Infrastructure:
               From {CNF} to {TH0}, {TPTP} v6.4.0},
  journal   = {Journal of Automated Reasoning},
  volume    = {59},
  number    = {4},
  pages     = {483--502},
  year      = {2017},
  doi       = {10.1007/s10817-017-9407-7},
}

@inproceedings{bentkamp_blanchette_cruanes_zipperposition,
  author    = {Bentkamp, Alexander and Blanchette, Jasmin Christian and
               Cruanes, Simon and Waldmann, Uwe},
  title     = {Superposition for Lambda-Free Higher-Order Logic},
  booktitle = {{IJCAR} 2018},
  series    = {LNCS},
  volume    = {10900},
  pages     = {28--46},
  publisher = {Springer},
  year      = {2018},
  doi       = {10.1007/978-3-319-94205-6\_3},
}

@inproceedings{schulz_e_prover,
  author    = {Schulz, Stephan},
  title     = {System Description: {E} 1.8},
  booktitle = {{LPAR-19}},
  year      = {2013},
  doi       = {10.1007/978-3-642-45221-5\_49},
}

@inproceedings{kovacs_voronkov_vampire,
  author    = {Kov{\'a}cs, Laura and Voronkov, Andrei},
  title     = {First-Order Theorem Proving and {Vampire}},
  booktitle = {{CAV} 2013},
  year      = {2013},
  doi       = {10.1007/978-3-642-39799-8\_1},
}

@inproceedings{c3:Yang2011,
  author = {Yang, Xiang and Chen, Yang and Eide, Eric and Regehr, John},
  title = {Finding and understanding bugs in C compilers},
  boottitle={{PLDI '11}},
  booktitle = {Proceedings of the 32nd ACM SIGPLAN Conference on Programming Language Design and Implementation},
  year = {2011},
  pages = {283--294},
  publisher = {ACM},
  doi = {10.1145/1993498.1993532},
  url = {https://doi.org/10.1145/1993498.1993532},
}

@article{10.1145/3428264,
    author = {Livinskii, Vsevolod and Babokin, Dmitry and Regehr, John},
    title = {Random testing for {C} and {C++} compilers with {YARPGen}},
    year = {2020},
    issue_date = {November 2020},
    publisher = {ACM},
    volume = {4},
    number = {OOPSLA},
    doi = {10.1145/3428264},
    journal = {Proc. ACM Program. Lang.},
    articleno = {196},
    numpages = {25},
}

@inproceedings{grayc2023,
author = {Even-Mendoza, Karine and Sharma, Arindam and Donaldson, Alastair F. and Cadar, Cristian},
title = {{GrayC}: Greybox Fuzzing of Compilers and Analysers for {C}},
year = {2023},
isbn = {9798400702211},
publisher = {Association for Computing Machinery},
address = {New York, NY, USA},
url = {https://doi.org/10.1145/3597926.3598130},
doi = {10.1145/3597926.3598130},
booktitle = {Proceedings of the 32nd ACM SIGSOFT International Symposium on Software Testing and Analysis},
pages = {1219–1231},
numpages = {13},
location = {Seattle, WA, USA},
series = {ISSTA 2023}
}

@article{c4:Yang2023,
    author = {Yang, Chenyuan and Deng, Yinlin and Lu, Runyu and Yao, Jiayi and Liu, Jiawei and Jabbarvand, Reyhaneh and Zhang, Lingming},
    title = {{WhiteFox}: White-Box Compiler Fuzzing Empowered by Large Language Models},
    year = {2024},
    issue_date = {October 2024},
    publisher = {ACM},
    volume = {8},
    number = {OOPSLA2},
    doi = {10.1145/3689736},
    journal = {Proc. ACM Program. Lang.},
    articleno = {296},
    numpages = {27},
}

@inproceedings{c5:Xia2024,
    author = {Xia, Chunqiu Steven and Paltenghi, Matteo and Le Tian, Jia and Pradel, Michael and Zhang, Lingming},
    title = {{Fuzz4All}: Universal Fuzzing with Large Language Models},
    year = {2024},
    isbn = {9798400702174},
    publisher = {ACM},
    doi = {10.1145/3597503.3639121},
    booktitle_authors = {Proceedings of the IEEE/ACM 46th International Conference on Software Engineering},
    booktitle={ICSE '24},
    articleno = {126},
    numpages = {13},
    series = {ICSE '24}
}

@INPROCEEDINGS{11121722,
    author={Even-Mendoza, Karine and Menéndez, Héctor D. and Langdon, W.B and Dakhama, Aidan and Petke, Justyna and Bruce, Bobby R.},
    booktitle_author={2025 IEEE/ACM 47th International Conference on Software Engineering: Software Engineering in Practice (ICSE-SEIP)}, 
    booktitle={ICSE-SEIP}, 
    title={{Search+LLM}-Based Testing for {ARM} Simulators}, 
    year={2025},
    volume={},
    number={},
    pages={469-480},
    doi={10.1109/ICSE-SEIP66354.2025.00047},
}

@article{FuzzQ,
    author = {Klimis, Vasileios and Bensoussan, Avner and Chachkarova, Elena and Even-Mendoza, Karine and Fortz, Sophie and Lenihan, Connor},
    title = {Shaking Up Quantum Simulators with Fuzzing and Rigour},
    year = {2025},
    publisher = {ACM},
    volume = {9},
    number = {OOPSLA2},
    doi = {10.1145/3763100},
    journal = {Proc. ACM Program. Lang.},
    articleno = {322},
    numpages = {29},
}

@inproceedings {285385,
    author = {Zu-Ming Jiang and Jia-Ju Bai and Zhendong Su},
    title = {{DynSQL}: Stateful Fuzzing for Database Management Systems with Complex and Valid {SQL} Query Generation},
    booktitle_author = {Proceedings of the 32nd USENIX Conference on Security Symposium (USENIX Security 23)},
        booktitle = {USENIX Security},
    year = {2023},
    isbn = {978-1-939133-37-3},
    pages = {4949--4965},
    articleno = {277},
    numpages = {17},
    series = {SEC '23},
    publisher = {USENIX  Assoc.},
    doi={10.5555/3620237.3620514},
}

@inproceedings{meng2024large,
    title={Large language model guided protocol fuzzing},
    author={Meng, Ruijie and Mirchev, Martin and B{\"o}hme, Marcel and Roychoudhury, Abhik},
    booktitle_author={Proceedings of the 31st Annual Network and Distributed System Security Symposium (NDSS)},
    booktitle={NDSS},
    volume={2024},
    year={2024},
    url={https://dx.doi.org/10.14722/ndss.2024.24556}
}

@inproceedings {LLM:Fuzzer:2024,
    author = {Jiahao Yu and Xingwei Lin and Zheng Yu and Xinyu Xing},
    title = {{LLM-Fuzzer}: Scaling Assessment of Large Language Model Jailbreaks},
    booktitle_authors = {33rd USENIX Security Symposium (USENIX Security 24)},
    booktitle =  {USENIX Security},
    year = {2024},
    isbn = {978-1-939133-44-1},
    pages = {4657--4674},
    url = {https://www.usenix.org/conference/usenixsecurity24/presentation/yu-jiahao},
    publisher = {USENIX  Assoc.},
}

@article{even2022csmithedge,
    title={{CsmithEdge}: more effective compiler testing by handling undefined behaviour less conservatively},
    author={Even-Mendoza, Karine 
    and Cadar, Cristian 
    and Donaldson, Alastair F},
    journal={Empirical Software Engineering},
    volume={27},
    number={6},
    pages={129},
    year={2022},
    publisher={Springer},
    doi = {10.1007/s10664-022-10146-1},
}

@INPROCEEDINGS{5070546,
    author={Ganesh, Vijay and Leek, Tim and Rinard, Martin},
    booktitle_author={2009 IEEE 31st International Conference on Software Engineering}, 
    booktitle={ICSE '09},
    title={Taint-based directed whitebox fuzzing}, 
    year={2009},
    volume={},
    number={},
    pages={474-484},
    doi={10.1109/ICSE.2009.5070546},
    isbn = {9781424434534},
    publisher = {{IEEE}},
    numpages = {11},
    series = {ICSE '09}
}

@inproceedings{Even-Mendoza:2026:SSBSE,
author = {Even-Mendoza, Karine and Obiri, Janine and Dakhama, Aidan and McMinn, Phil and Langdon, W. B.},
title = {Fuzz3: Entropy as a Third Oracle},
year = {2026},
isbn = {978-3-032-30698-2},
publisher = {Springer-Verlag},
address = {Berlin, Heidelberg},
url = {https://doi.org/10.1007/978-3-032-30699-9_9},
doi = {10.1007/978-3-032-30699-9_9},
booktitle = {Search-Based Software Engineering: 18th International Symposium, SSBSE 2026, Montreal, QC, Canada, July 5–6, 2026, Proceedings},
pages = {107–113},
numpages = {7}
}

@inproceedings{10.1145/3368089.3409748,
author = {B\"{o}hme, Marcel and Man\`{e}s, Valentin J. M. and Cha, Sang Kil},
title = {Boosting fuzzer efficiency: an information theoretic perspective},
year = {2020},
isbn = {9781450370431},
publisher = {Association for Computing Machinery},
address = {New York, NY, USA},
url = {https://doi.org/10.1145/3368089.3409748},
doi = {10.1145/3368089.3409748},
booktitle = {Proceedings of the 28th ACM Joint Meeting on European Software Engineering Conference and Symposium on the Foundations of Software Engineering},
pages = {678–689},
numpages = {12},
location = {Virtual Event, USA},
series = {ESEC/FSE 2020}
}

@inproceedings{10.5555/1855741.1855756,
author = {Cristian Cadar and Daniel Dunbar and Dawson Engler},
title = {{KLEE}: Unassisted and Automatic Generation of {High-Coverage} Tests for Complex Systems Programs},
booktitle = {8th USENIX Symposium on Operating Systems Design and Implementation (OSDI 08)},
year = {2008},
address = {San Diego, CA},
url = {https://www.usenix.org/conference/osdi-08/klee-unassisted-and-automatic-generation-high-coverage-tests-complex-systems},
publisher = {USENIX Association},
month = dec
}

@article{10.1145/96267.96279,
author = {Miller, Barton P. and Fredriksen, Lars and So, Bryan},
title = {An empirical study of the reliability of UNIX utilities},
year = {1990},
issue_date = {Dec. 1990},
publisher = {{ACM}},
volume = {33},
number = {12},
doi = {10.1145/96267.96279},
journal = {Commun. ACM},
pages = {32–44},
numpages = {13}
}

@inproceedings{ApkFuzz,
author = {Even-Mendoza, Karine and Dakhama, Aidan and Berger, Harel},
title = {ApkFuzz: Search-Based Fuzzing for Android APK Vulnerability Discovery},
year = {2026},
isbn = {978-3-032-30698-2},
publisher = {Springer-Verlag},
address = {Berlin, Heidelberg},
url = {https://doi.org/10.1007/978-3-032-30699-9_13},
doi = {10.1007/978-3-032-30699-9_13},
booktitle = {Search-Based Software Engineering: 18th International Symposium, SSBSE 2026, Montreal, QC, Canada, July 5–6, 2026, Proceedings},
pages = {135–141},
numpages = {7}
}

@inproceedings{LibAFL,
author = {Fioraldi, Andrea and Maier, Dominik Christian and Zhang, Dongjia and Balzarotti, Davide},
title = {{LibAFL}: A Framework to Build Modular and Reusable Fuzzers},
year = {2022},
isbn = {9781450394505},
publisher = {{ACM}},
doi = {10.1145/3548606.3560602},
booktitle_author = {Proceedings of the 2022 ACM SIGSAC Conference on Computer and Communications Security},
pages = {1051–1065},
numpages = {15},
series = {CCS '22},
booktitle={CCS '22},
}

@inproceedings{Sapienz,
author = {Mao, Ke and Harman, Mark and Jia, Yue},
title = {Sapienz: multi-objective automated testing for Android applications},
year = {2016},
publisher = {{ACM}},
isbn = {9781450343909},
url = {https://doi.org/10.1145/2931037.2931054},
doi = {10.1145/2931037.2931054},
booktitle = {Proceedings of the 25th International Symposium on Software Testing and Analysis},
pages = {94–105},
numpages = {12},
series = {ISSTA 2016}
}

@inproceedings{creduce,
author = {Regehr, John and Chen, Yang and Cuoq, Pascal and Eide, Eric and Ellison, Chucky and Yang, Xuejun},
title = {Test-case reduction for C compiler bugs},
year = {2012},
publisher = {{ACM}},
doi = {10.1145/2254064.2254104},
url = {https://doi.org/10.1145/2254064.2254104},
booktitle = {Proceedings of the 33rd ACM SIGPLAN Conference on Programming Language Design and Implementation},
pages = {335–346},
numpages = {12},
series = {PLDI '12}
}

@manual{wenzel2025isabelle,
  author      = {Makarius Wenzel},
  title       = {The Isabelle/Isar Implementation},
  year        = {2026},
  note        = {\url{https://isabelle.in.tum.de/dist/Isabelle2025-2/doc/implementation.pdf}},
  institution = {Technische Universit{\"a}t M{\"u}nchen}
}

@article{10.1145/358198.358210,
author = {Thompson, Ken},
title = {Reflections on trusting trust},
year = {1984},
issue_date = {Aug 1984},
publisher = {Association for Computing Machinery},
address = {New York, NY, USA},
volume = {27},
number = {8},
issn = {0001-0782},
url = {https://doi.org/10.1145/358198.358210},
doi = {10.1145/358198.358210},
journal = {Commun. ACM},
month = aug,
pages = {761–763},
numpages = {3}
}

@misc{ken:thompson:hack,
    key = {The Ken Thompson Hack on Wiki C2},
    author = {{The Ken Thompson Hack on Wiki C2}},
    howpublished = {\url{https://wiki.c2.com/?TheKenThompsonHack}},
    year = {Retrieved April 21, 2023},
}

@inproceedings{BugsWildEASE2026,
title = "Hot Fixing in the Wild",
author = "Carol Hanna and Karine Even-Mendoza and Langdon, \{William B.\} and \{Zamorano L{\'o}pe\}, Mar and Justyna Petke and Federica Sarro",
year = "2026",
month = apr,
day = "2",
language = "English",
booktitle = "International Conference on Evaluation and Assessment in Software Engineering (EASE), 2026",
}

@misc{finding1,
  author       = {{Poly/ML mailing list - Example 1}},
  title        = {Discussion of qualified identifier lexical behaviour},
  alt_howpublished = {\url{https://lists.polyml.org/hyperkitty/list/polyml@lists.polyml.org/thread/6UTTRM56O4WOYY4OHG7KCO64N2XSJOYA/}},
  howpublished = {\url{https://anon.4.review}},
  note         = {19 March 2026}
}

@misc{polyml_issue_272,
  author       = {{Poly/ML Developers}},
  title        = {Issue Anon4Review: Overloaded subtraction causes segmentation fault},
  alt_title        = {Issue 272: Overloaded subtraction causes segmentation fault},
  alt_howpublished = {\url{https://github.com/polyml/polyml/issues/272}},
  howpublished = {\url{https://anon.4.review}},
  note={16 April 2026}
}

@misc{finding8,
  author       = {{Poly/ML Developers}},
  title        = {Freeze the type of an overloaded function or literal if it has to be assigned a default type. Leaving it as overloaded would allow it to be changed later.  This was previously done but the code had not been reinstated after the recent rewrite of the type-checker.},
  alt_howpublished = {\url{https://github.com/polyml/polyml/commit/cf7b84a37e19a4cbcc38592bb3b1baa1af66106a}},
  howpublished = {\url{https://anon.4.review}},
  note={19 April 2026}
}

@misc{glowacki2026pide,
  alt_author       = {Bartosz Glowacki},
  author       = {anon4review},
  title        = {{Re: [Isabelle] [ISSUE] PIDE reports wrong error line and message for `by sorry' before `qed' in calc proof}},
  howpublished = {Isabelle Users Mailing List},
  year         = {2026},
  month        = apr,
  note         = {Email dated 13 April 2026},
  alt_url          = {https://lists.cam.ac.uk/sympa/arc/cl-isabelle-users/2026-04/msg00019.html},
  url = {https://anon.4.review},
}

@misc{isabelle_delay_fix,
  author       = {{Isabelle Development Team}},
  title        = {Fix for exception handling in Delay.run},
  year         = {2026},
  howpublished = {Isabelle repository changeset},
  url = {https://anon.4.review},
  alt_url      = {https://isabelle.in.tum.de/repos/isabelle/rev/8575712445d4}
}

@misc{isabelle_delay_report,
  author       = {anon4review},
  title        = {Isabelle development mailing list discussion on global event timer termination},
  howpublished = {Isabelle Development Mailing List},
  year         = {2026},
  month        = apr,
  url ={https://anon.4.review},
  alt_url          = {https://lists.cam.ac.uk/sympa/arc/cl-isabelle-users/2026-04/msg00002.html}
}

@misc{xu_2026_zipperposition_issue102,
  author       = {anon4review},
  title        = {Parser Bug: Rejected Variable Names},
  howpublished = {Zipperposition GitHub issue anon4review},
  year         = {2026},
  month        = mar,
  url ={https://anon.4.review},
  alt_url          ={https://github.com/sneeuwballen/zipperposition/issues/102}
}

@misc{xu_2026_zipperposition_pr103,
  author       = {anon4review},
  title        = {Fix Parser Bug: Allow {TPTP} Keywords as Symbol Names in atomic\_word},
  howpublished = {Zipperposition GitHub pull request anon4review},
  year         = {2026},
  month        = apr,
  url ={https://anon.4.review},
  alt_url          ={https://github.com/sneeuwballen/zipperposition/pull/103},
  note         = {Merged}
}

@inproceedings{brummayer2009fuzzing,
  author    = {Robert Brummayer and Armin Biere},
  title     = {Fuzzing and Delta-Debugging {SMT} Solvers},
  booktitle = {Proceedings of the 7th International Workshop on Satisfiability Modulo Theories (SMT)},
  pages     = {1--5},
  publisher = {ACM},
  year      = {2009},
  doi       = {10.1145/1670412.1670413}
}

@inproceedings{winterer2020yinyang,
  author    = {Dominik Winterer and Chengyu Zhang and Zhendong Su},
  title     = {Validating {SMT} Solvers via Semantic Fusion},
  booktitle = {Proceedings of the 41st ACM SIGPLAN Conference on Programming Language Design and Implementation (PLDI)},
  pages     = {718--730},
  publisher = {ACM},
  year      = {2020},
  doi       = {10.1145/3385412.3385985}
}

@article{winterer2020opfuzz,
  author    = {Dominik Winterer and Chengyu Zhang and Zhendong Su},
  title     = {On the Unusual Effectiveness of Type-Aware Operator Mutations for Testing {SMT} Solvers},
  journal   = {Proceedings of the ACM on Programming Languages},
  volume    = {4},
  number    = {OOPSLA},
  pages     = {193:1--193:25},
  year      = {2020},
  doi       = {10.1145/3428261}
}

@article{mckeeman1998differential,
  author    = {William M. McKeeman},
  title     = {Differential Testing for Software},
  journal   = {Digital Technical Journal},
  volume    = {10},
  number    = {1},
  pages     = {100--107},
  year      = {1998},
  url={https://shiftleft.com/mirrors/www.hpl.hp.com/hpjournal/dtj/vol10num1/vol10num1art9.pdf}
}

@inproceedings{le2014emi,
  author    = {Vu Le and Mehrdad Afshari and Zhendong Su},
  title     = {Compiler Validation via Equivalence Modulo Inputs},
  booktitle = {Proceedings of the 35th ACM SIGPLAN Conference on Programming Language Design and Implementation (PLDI)},
  pages     = {216--226},
  publisher = {ACM},
  year      = {2014},
  doi       = {10.1145/2594291.2594334}
}

@inproceedings{groce2012swarm,
  author    = {Alex Groce and Chaoqiang Zhang and Eric Eide and Yang Chen and John Regehr},
  title     = {Swarm Testing},
  booktitle = {Proceedings of the 2012 International Symposium on Software Testing and Analysis (ISSTA)},
  pages     = {78--88},
  publisher = {ACM},
  year      = {2012},
  doi       = {10.1145/2338965.2336763}
}

@inproceedings{bohme2010judgement,
  author    = {Sascha B{\"o}hme and Tobias Nipkow},
  title     = {{Sledgehammer}: Judgement Day},
  booktitle = {Automated Reasoning, 5th International Joint Conference (IJCAR)},
  series    = {LNCS},
  volume    = {6173},
  pages     = {107--121},
  publisher = {Springer},
  year      = {2010},
  doi       = {10.1007/978-3-642-14203-1_9}
}

@article{czajka2018hammer,
  author    = {{\L}ukasz Czajka and Cezary Kaliszyk},
  title     = {Hammer for {Coq}: Automation for Dependent Type Theory},
  journal   = {Journal of Automated Reasoning},
  volume    = {61},
  number    = {1--4},
  pages     = {423--453},
  year      = {2018},
  doi       = {10.1007/s10817-018-9458-4}
}

@article{huet1975unification,
  author    = {G{\'e}rard P. Huet},
  title     = {A Unification Algorithm for Typed $\lambda$-Calculus},
  journal   = {Theoretical Computer Science},
  volume    = {1},
  number    = {1},
  pages     = {27--57},
  year      = {1975},
  doi       = {10.1016/0304-3975(75)90011-0}
}

@techreport{smtlib,
  author      = {Clark Barrett and Pascal Fontaine and Cesare Tinelli},
  title       = {The {SMT-LIB} Standard: Version 2.6},
  institution = {Department of Computer Science, The University of Iowa},
  year        = {2017},
  note        = {Available at \url{https://smt-lib.org}}
}

\end{document}